\documentclass[fleqn,10pt]{wlscirep}
\usepackage[utf8]{inputenc}
\usepackage[T1]{fontenc}

\usepackage{lineno,hyperref}
\renewcommand{\harvardurl}[1]{\url{#1}}
\usepackage{amsmath,amssymb,graphicx,makecell}
\usepackage{booktabs}
\usepackage{listings}
\usepackage{xcolor}
\usepackage{enumitem}
\graphicspath{{./fig/}}
\usepackage{threeparttable}
\usepackage{float}

\usepackage{algorithmic}
\usepackage[linesnumbered, ruled, vlined]{algorithm2e}
\usepackage{footnote}

\usepackage{verbatim}
\usepackage{soul}
\usepackage{xurl} 

\ifdefined\MainPaperOnly
\else
  \usepackage{multibib}
  \makeatletter
  \def\@extra@binfo{@App}
  \makeatother
  \newcites{App}{References}
  \makeatletter
  \def\@extra@binfo{}
  \makeatother
  \bibliographystyleApp{agsm}
  \makeatletter
  \newcommand*{\AppCited}{\gdef\AppHasCites{}}
  \@for\@tempa:=cite,citep,citet,citealp,citealt,nocite\do{%
    \expandafter\let\csname mbOrig@\@tempa App\expandafter\endcsname\csname\@tempa App\endcsname
    \expandafter\edef\csname\@tempa App\endcsname{\noexpand\AppCited\expandafter\noexpand\csname mbOrig@\@tempa App\endcsname}%
  }
  \makeatother
\fi

\title{Data Center Flexibility Mitigates Costs and Emissions Across Coal Policy Pathways: Evidence from the U.S. Midwest}

\author[1*]{Dipanjan Ghose}
\author[1*]{Wangbo Tang}
\author[1]{Jun He}
\author[1]{Haixiang Sun}
\author[1]{David R Johnson}
\author[1,$\dagger$]{Andrew L Liu}
\author[1,$\dagger$]{S Sivaranjani}

\affil[*]{\textit{These authors contributed equally to this work.}}
\affil[1]{Purdue University, West Lafayette, IN, United States}

\affil[$\dagger$]{Corresponding author: andrewliu@purdue.edu, sseetha@purdue.edu}

\begin{abstract}
Rapid data center (DC) growth strains electricity systems, but the resulting costs and emissions depend on how demand is served. Using the U.S. Midwest as a case study, a region 
historically reliant on coal, we investigate
how intraday DC demand flexibility influences long-term
generation investment, system costs, and emissions
under contrasting coal-policy pathways. Through multiperiod 
capacity expansion modeling, we find that flexible DC demand shifts generation 
investment from natural gas toward solar power by aligning electricity 
consumption with solar availability. Under high data center growth, 
$\pm$50\% hourly demand flexibility increases solar capacity by 18.7 GW 
and reduces natural gas capacity by 16.8 GW in 2046, leaving total 
installed capacity nearly unchanged. Lower fuel expenditures account for 
81\% of the \$5.97 billion in discounted system cost savings. Across data 
center growth scenarios, $\pm$50\% flexibility reduces annual CO$_2$ and 
NO$_x$ emissions by 4.8--6.2\% and 5.8--6.0\%, respectively, in 2046, 
although intermediate flexibility levels can increase emissions when 
coal generation increases. Retaining selected coal plants provides 
modest cost savings at the expense of higher emissions, whereas the 
modeled 2024 EPA Section 111 requirements substantially reduce emissions 
at higher system costs. Data center flexibility delivers additional cost 
and carbon reductions under both policy pathways. These findings highlight 
the value of flexible computing in enabling a less fuel-intensive 
generation portfolio, beyond its conventional role in reducing peak 
demand and infrastructure requirements.
\end{abstract}

\makeatletter
\let\PaperTitle\@title
\let\PaperAuthors\@author
\makeatother

\begin{document}

\ifdefined\MainPaperOnly
  \newcommand{\appendixref}[1]{\ref*{appendix-#1}}
\else
  \newcommand{\appendixref}[1]{\ref{#1}}
\fi

\raggedbottom
\rfoot{\small\sffamily\bfseries\thepage/\pageref{PaperLastPage}}%
\maketitle

\section*{Introduction}

The rapid expansion of artificial intelligence (AI) and data centers
(DCs) is transforming electricity demand, creating new challenges
for power-system investment, operating costs, and emissions.
The Electric Power Research Institute (EPRI) estimates that DCs could
account for 9--17\% of U.S. electricity consumption by 2030,
up from approximately 4--5\% today
\citep{epri2026poweringintelligence}. 
The International Energy
Agency further projects that DCs will constitute approximately
half of U.S. electricity demand growth through 2030
\citep{IEA_Electricity2026}. However, this growth is geographically uneven, with its
environmental consequences also varying across locations
\citep{HernandezCortes2026}. For instance, while DCs could comprise around 20\% of electricity consumption in seven U.S.
states by 2030, this share could reach as high as 57\%
in the state of Virginia alone \citep{epri2026poweringintelligence}. Accommodating this growth will require substantial investment
in electricity supply infrastructure, but its economic and
environmental consequences depend on more than just the amount of
electricity consumed. When DCs use electricity can influence which generation technologies are built, how existing plants are operated, and ultimately the costs and emissions of meeting future demand. These investment and operating decisions, in turn, are shaped by environmental regulations and policies governing the retirement of existing power plants.

Flexibility in DC operations offers a potential means
of mitigating these impacts. By rescheduling computational
workloads or adjusting power consumption, DCs can shift
electricity demand away from system peaks without necessarily
reducing total electricity use. Recent field demonstrations
have established the technical feasibility of such adjustments.
For example, a 256-GPU cluster running AI workloads achieved
a 25\% reduction in power consumption for three hours while
maintaining quality-of-service guarantees
\citep{Colangelo2026}. From a power-system perspective,
flexibility can reduce peak capacity requirements and shift
consumption toward periods of greater renewable availability.
Yet lower system costs do not necessarily imply lower emissions.
Using generation investment and dispatch models for three U.S.
power systems, \citet{senga2026flexible} found that DC
flexibility consistently reduced costs but could either
increase or decrease emissions. In the Mid-Atlantic, flexibility
increased coal utilization and emissions, whereas renewable
integration produced different outcomes in regions with more
favorable renewable generation conditions. The environmental
value of flexible demand therefore depends on which generation
resources respond to the shifted consumption.

This dependence raises a further question: \textit{How do environmental regulations governing power generation and policies affecting coal plant retirements influence the economic and environmental value of DC flexibility?} Demand shifting
changes the relative value of generation technologies through
both hourly operation and long-term investment. Coal policies
can alter these same decisions by changing which existing
plants remain available and the costs of operating or
retrofitting them. Retiring coal capacity may increase
investment in natural gas or renewables, while retaining
existing plants may avoid replacement investments but
increase fossil-fuel generation. These changes can affect
which resources benefit from flexible demand and which
resources are displaced. Although previous research has
identified the competing renewable integration and fossil-fuel
utilization effects of DC flexibility \citep{senga2026flexible},
their interaction with alternative coal regulation and
retirement pathways remains less well understood.

The U.S. Midwest provides a particularly compelling case study  for examining
these interactions, as the Midcontinent Independent System
Operator (MISO) region combines substantial existing coal
and natural-gas generation, growing renewable investment,
and rapidly expanding DC demand. MISO estimates that DC
electricity demand could increase by 42--80 TWh by 2030,
rising to 149--241 TWh of additional annual demand by 2044
\citep{MISO2024}. This combination makes MISO a relevant
setting for evaluating how DC flexibility interacts with
generation investment and environmental policy.
The region's future generation portfolio is also influenced by changing federal
environmental policies and interventions in scheduled coal
retirements. The Cross-State Air Pollution Rule (CSAPR)
regulates interstate air pollution through emissions allowance
programs \citep{EPA_CSAPR}, while the 2024 Clean Air Act
Section 111 greenhouse-gas guidelines established compliance
pathways for existing coal plants involving retirement,
natural-gas co-firing, or carbon capture and storage
\citep{EPA_Section111_2024}. The Environmental Protection
Agency subsequently finalized a repeal of the existing-unit
guidelines in September 2026, effective November 16, 2026
\citep{EPA2026}. Separately, federal emergency orders have
required selected coal plants scheduled for retirement to
remain available for operation \citep{DOE2026}. These
developments create contrasting coal policy pathways with
potentially important consequences for generation investment,
system costs, and emissions.

Here, we investigate how DC flexibility interacts with these
policy pathways using a multiperiod capacity-expansion and
dispatch model of the MISO power system based on SWITCH
\citep{Johnston2019}. We construct geographically resolved
DC demand projections from operating and announced facilities
and evaluate three growth scenarios with hourly flexibility
levels ranging from 0 to 50\%, while preserving daily
electricity consumption. The model jointly optimizes
generation investment, retirement, and dispatch, incorporating
CSAPR NO$_x$ allowance costs. Against this common baseline,
we separately examine two policy counterfactuals: extending
the operation of three coal plants in Indiana and Michigan
beyond their scheduled retirements, and imposing the original
2024 Section 111 requirements. This framework allows us to
quantify how flexibility affects generation investments,
operating costs, and emissions under substantially different
coal policy assumptions.

We find that DC flexibility mitigates both system costs and
CO$_2$ emissions across the modeled coal policy pathways,
principally by reshaping long-term generation investment
and displacing fossil-fuel generation. Under high DC growth,
50\% flexibility reduces installed natural-gas capacity by
16.8 GW and increases solar capacity by 18.7 GW in 2046.
Natural-gas generation falls by 47.1 TWh, while wind and
solar generation together increase by 50.3 TWh. These
changes reduce full-horizon discounted system costs by
\$5.97 billion, with approximately 81\% of the savings
coming from lower fuel expenditures, and reduce annual
CO$_2$ emissions by 21.0 Mt (6.2\%) in 2046. Thus, the
economic value of flexibility extends beyond avoided peak
capacity investment to changes in the generation portfolio
and its operating costs.

The policy comparisons reveal a complementary, but distinct,
set of effects. Imposing the modeled 2024 Section 111
requirements reduces 2046 CO$_2$ emissions by 27.1\%,
but increases discounted system costs by 4.9\% relative
to the CSAPR baseline. Even under these substantially
different generation conditions, 50\% DC flexibility
reduces discounted costs by a further \$6.05 billion and
2046 CO$_2$ emissions by 6.9\% relative to inflexible
operation under the same policy. Conversely, retaining
the three coal plants modestly lowers system costs but
increases CO$_2$ emissions, while the benefits of DC
flexibility persist under either retirement assumption.
The effects on NO$_x$ are less uniform, with intermediate
flexibility levels increasing emissions in some cases
despite reductions in CO$_2$. Together, these findings demonstrate that the
economic and environmental benefits of flexibility must
be distinguished from the consequences of the generation
policies under which it operates.

Our results establish DC flexibility as a valuable
demand-side resource that can complement coal-retirement
and environmental policies while reducing the costs
and carbon emissions associated with rapid electricity
demand growth. Its value extends beyond flattening
electricity demand to fundamentally reshaping generation
investments and operating decisions. Although MISO
serves as the regional testbed, the underlying
interactions between temporal demand flexibility,
generation substitution, and environmental regulation
are relevant to electricity systems facing similar
pressures from growing DC demand and evolving
generation portfolios. The distinct responses of
CO$_2$ and NO$_x$ further demonstrate the importance
of evaluating environmental outcomes beyond aggregate
fossil-fuel generation. These findings provide a
broader basis for recognizing flexible DC demand as
a strategic resource in long-term electricity planning,
whose economic and environmental value should be
evaluated jointly with decisions governing the
future generation fleet.

\section*{Results}


\subsection*{Spatial and temporal modeling of data center demand in the MISO region}
\begin{figure}[!htbp]
    \centering
    \IfFileExists{Figure_1.pdf}{%
\includegraphics[width=1\linewidth]{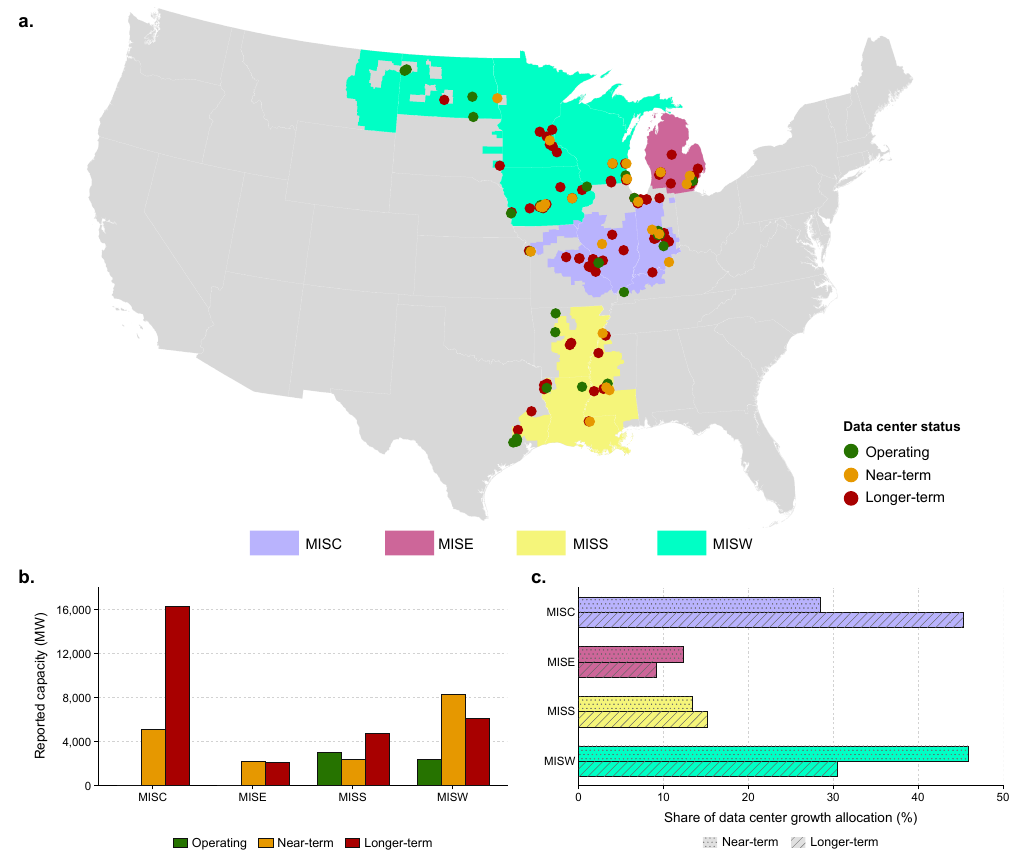}%
}{%
    \PackageWarningNoLine{CLEANZEN}{Missing figure file Figure_1.pdf; showing an explicit placeholder}%
    \fbox{\parbox[c][0.19\textheight][c]{\dimexpr\linewidth-2\fboxsep-2\fboxrule\relax}{%
        \centering\sffamily\small
        \textbf{Original figure PDF not supplied}\\[5pt]
        \texttt{\detokenize{Figure_1.pdf}}\\[5pt]
        Restore this original PDF in the Figures folder.\\
        This frame is not a plot of model results.}}%
}
    \caption{\textbf{Spatial characterization and allocation of DC demand
in the MISO region.}
\textbf{a,} Geographic distribution of 139 operating and announced
DC projects across four aggregated SWITCH load zones. Projects are classified as operating
(Operating and Expanding), near-term (Approved, Permitted,
and Under-construction), or longer-term (Planned and Proposed).
\textbf{b,} Reported DC capacity by load zone and project status.
Only projects with usable reported capacity are included in
the aggregation, although all identified projects are mapped.
\textbf{c,} Regional allocation weights for projected DC demand
growth, calculated from each zone's share of reported announced
capacity. Near-term weights use Approved, Permitted, and
Under-construction projects, while longer-term weights include
all announced future projects. These weights are applied to
incremental demand through 2030 and from 2031 onward,
respectively, with previously allocated demand retained
in its original zone.}
    \label{fig:dc_location}
\end{figure}

DC development across the MISO region is substantial but
geographically concentrated. Using the U.S. DC Map database
and publicly available project records~\citep{dcmap2026},
we identify 139 operating and announced DC projects and
assign them to four aggregated SWITCH load zones derived
from Integrated Planning Model (IPM) regions: central (MISC),
eastern (MISE), southern (MISS), and western (MISW). Of these projects, 68 have usable reported
capacity values (Fig.~\ref{fig:dc_location}a).
Operating and expanding facilities account for 5.43 GW
of reported capacity in 2026, corresponding to an estimated
average demand of 4.62 GW (40.46 TWh annually) at an
assumed 85\% utilization~\citep{senga2026flexible}.
We represent this demand using a flat hourly load profile 
\citep{pnnl2025im3epri}. Announced DC projects include 18.1 GW of approved, permitted,
or under-construction capacity and another 29.3 GW of
planned or proposed capacity (Fig.~\ref{fig:dc_location}b).
Near-term DC development is concentrated in MISW (45.9\%),
followed by MISC (28.5\%), whereas MISC accounts for the
largest share (45.3\%) of total announced future capacity
(Fig.~\ref{fig:dc_location}c).

We independently construct low, medium, and high DC demand
growth scenarios based on EPRI projections
\citep{epri2024poweringintelligence,epri2026poweringintelligence}.
The respective annual growth rates are 20\%, 26\%, and 32\%
through 2030; 6\%, 6.5\%, and 7\% during 2031-2044;
and 1\%, 2\%, and 3\% thereafter. Relative to the 2026
baseline of 40.46 TWh, these scenarios add approximately
43, 62, and 82 TWh of annual electricity demand by 2030,
broadly consistent with MISO's projected increase of
42-80 TWh~\citep{miso2024ltlf}. The resulting MISO-wide
demand increments are allocated across the four regions
using near-term project-capacity shares through 2030 and
longer-term shares from 2031 to 2046, while preserving
previously allocated demand (see Methods~\hyperref[subsec:dc_demand_projection]{Data-center demand construction}).

\subsection*{Inflexible data center demand necessitates greater natural gas investment}

\begin{figure}[!htbp]
    \centering
    \IfFileExists{Figure_2.pdf}{%
\includegraphics[width=1\linewidth]{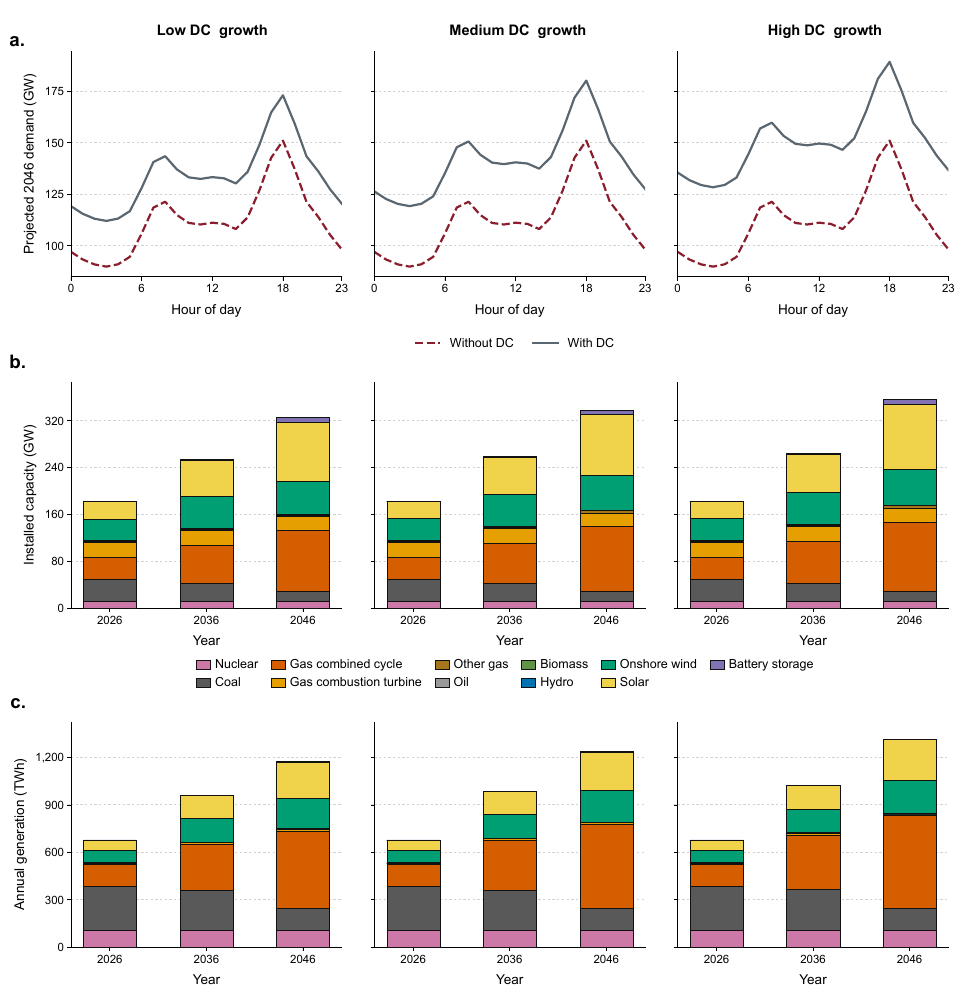}%
}{%
    \PackageWarningNoLine{CLEANZEN}{Missing figure file Figure_2.pdf; showing an explicit placeholder}%
    \fbox{\parbox[c][0.19\textheight][c]{\dimexpr\linewidth-2\fboxsep-2\fboxrule\relax}{%
        \centering\sffamily\small
        \textbf{Original figure PDF not supplied}\\[5pt]
        \texttt{\detokenize{Figure_2.pdf}}\\[5pt]
        Restore this original PDF in the Figures folder.\\
        This frame is not a plot of model results.}}%
}
    \caption{\textbf{Capacity expansion and generation outcomes under
    inflexible DC demand growth in MISO.}
    \textbf{a,} Representative-day hourly system demand in 2046
    under low, medium, and high DC growth scenarios.
    Dashed lines represent demand excluding the modeled DC additions,
    while solid lines include the additional DC load.
    \textbf{b,} Installed generation and storage power capacity
    by technology in 2026, 2036, and 2046 across the three
    growth scenarios.
    \textbf{c,} Corresponding annual electricity generation
    by technology and planning year. Battery generation represents
    gross discharge, where applicable. All panels represent
    inflexible DC demand (0\% demand shifting).}
    \label{fig:dc_no_flex}
\end{figure}

We first examine how projected DC demand growth affects
generation investment and dispatch in the MISO region without demand
flexibility, establishing a baseline case for subsequent
comparisons. We assemble power-system inputs using
PowerGenome~\citep{schivley2022powergenome}, incorporating
existing generation, retirement assumptions,
and projected technology and fuel costs (see Methods~\hyperref[subsec:regional_modeling]{MISO case study and data}). The model also accounts for NO$_x$ allowance costs under
CSAPR \citep{EPA_CSAPR}, with all monetary values expressed
in constant 2018 USD. In this baseline case, DC
electricity consumption is fixed hourly, requiring the
system to accommodate demand growth entirely through
generation investment and dispatch.

Fig.~\ref{fig:dc_no_flex}a illustrates the impact of
DC growth on hourly system demand in 2046. Relative to
the 151.0 GW evening peak without additional DC load,
peak demand increases by 14.5\%, 19.3\%, and 25.2\%
under low, medium, and high growth, respectively,
reaching 172.9-189.1 GW. The increase in minimum demand
is even greater, rising by 24.6-42.8\% from 89.9 GW
to 112.0-128.4 GW. Thus, DC growth substantially
increases electricity requirements throughout the day,
with the greatest relative impact occurring during
periods of otherwise low demand.

Total installed generation and storage capacity
nearly doubles from approximately 182 GW in 2026 to
325.2-355.9 GW by 2046, an increase of 79-96\%
across DC growth scenarios (Fig.~\ref{fig:dc_no_flex}b).
The difference in installed capacity between the high-
and low-growth scenarios widens from 9.6 GW in 2036
to 30.7 GW in 2046, more than tripling over the decade.
Of this additional capacity in 2046, combined-cycle
natural gas accounts for 14.4 GW (47.0\%), followed
by solar (10.5 GW; 34.2\%) and onshore wind
(4.9 GW; 16.0\%). By 2046, combined-cycle gas
becomes the largest installed-capacity category,
reaching 103.9-118.3 GW, while coal capacity
declines to 16.5 GW and nuclear remains at 12.7 GW
across scenarios. The combination of natural-gas and renewable expansion reflects their complementary operating characteristics,
with gas providing dispatchable generation during periods
of limited renewable availability, while solar and wind
contribute lower-cost electricity when available.

The growing role of natural gas is more evident in annual
generation (Fig.~\ref{fig:dc_no_flex}c). Total generation
increases from approximately 680 TWh in 2026 to
1,176.9-1,318.5 TWh by 2046, a 73-94\% increase
across DC growth scenarios. Although wind and solar
account for approximately 48\% of installed capacity,
they contribute only 35-36\% of annual generation.
Of the additional 141.6 TWh generated under high
relative to low DC growth in 2046, combined-cycle
gas supplies 95.0 TWh (67.1\%), while wind and solar
contribute 45.1 TWh (31.9\%). The substantially
larger contribution from gas to incremental generation
than capacity reflects its greater utilization and
dispatchability, particularly when renewable output
is limited. Consequently, annual CO$_2$ emissions
increase by 33.1 Mt (10.9\%), from 303.1 Mt under
low growth to 336.3 Mt under high growth. These findings demonstrate that accommodating growing
DC demand without flexibility drives substantial
natural-gas investment and generation, reinforcing
dependence on fossil fuels despite continued renewable
expansion.

\subsection*{Data center flexibility shifts investment toward renewables and reduces system costs}

\begin{figure}[!htbp]
    \centering
    \IfFileExists{Figure_3.pdf}{%
\includegraphics[width=1\linewidth]{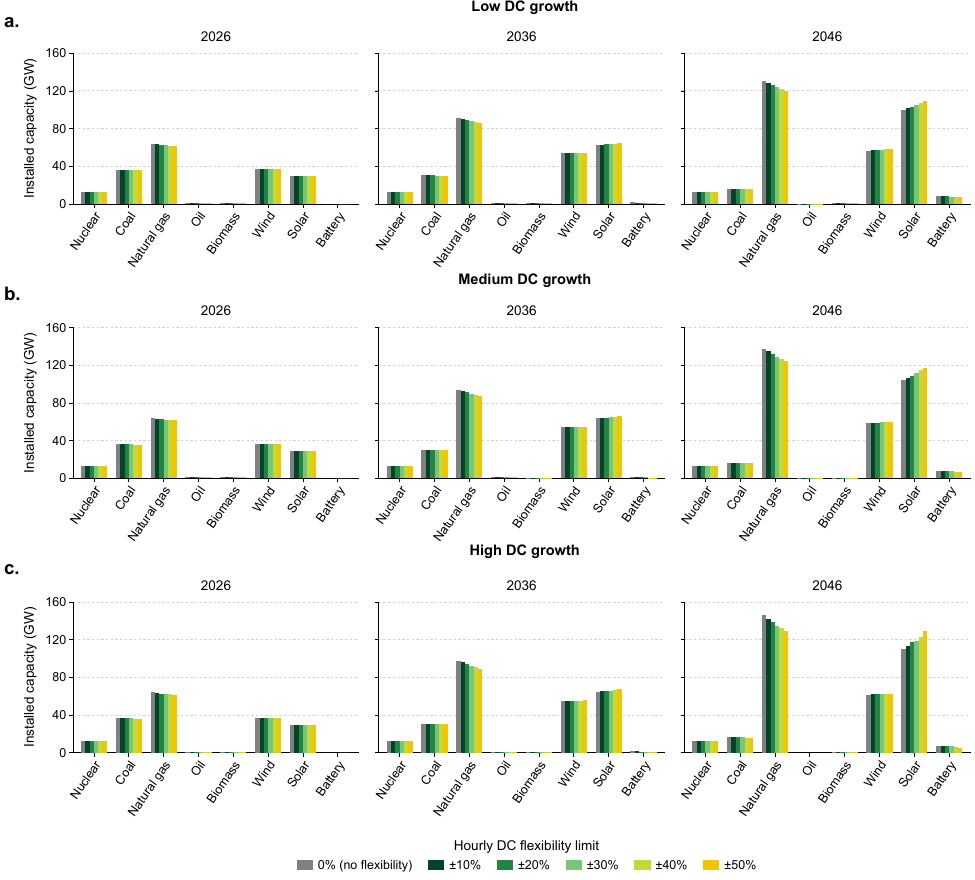}%
}{%
    \PackageWarningNoLine{CLEANZEN}{Missing figure file Figure_3.pdf; showing an explicit placeholder}%
    \fbox{\parbox[c][0.19\textheight][c]{\dimexpr\linewidth-2\fboxsep-2\fboxrule\relax}{%
        \centering\sffamily\small
        \textbf{Original figure PDF not supplied}\\[5pt]
        \texttt{\detokenize{Figure_3.pdf}}\\[5pt]
        Restore this original PDF in the Figures folder.\\
        This frame is not a plot of model results.}}%
}
    \caption{\textbf{Effects of DC demand flexibility on generation
    and storage capacity expansion in MISO.}
    \textbf{a,} Installed generation and storage capacity by
    technology under low DC growth in 2026, 2036, and 2046,
    evaluated across six hourly flexibility levels from
    0\% to $\pm50\%$ in 10-percentage-point increments.
    \textbf{b,} Corresponding installed capacity under
    medium DC growth.
    \textbf{c,} Corresponding installed capacity under
    high DC growth.
    Flexibility limits represent the maximum upward or
    downward adjustment relative to hourly DC demand,
    with total DC electricity consumption conserved
    within each representative day. All capacity values represent modeled installed power
capacity (GW), with existing-unit capacity based on
winter ratings; battery storage is reported in GW.}
    \label{fig:dc_flex_cap_exp}
\end{figure}

We next examine whether temporal flexibility in DC demand
can mitigate the investment and operating costs associated
with its projected growth. Emerging workload scheduling,
delayed computation, and power-management capabilities
allow DCs to adjust electricity consumption in response
to grid conditions while maintaining computational
requirements~\citep{acun2026investigating,senga2026flexible,chen2026defer}.
We evaluate hourly demand-shifting limits from 0\% to
$\pm50\%$ in 10\% increments across all three DC growth
scenarios, allowing consumption to shift within each day
while preserving total daily energy requirements (see Methods~\hyperref[subsec:dc_flexibility]{Temporal demand flexibility and power balance}).

Increasing DC flexibility substantially alters the optimal
generation portfolio, with the largest changes emerging in
later investment periods (Fig.~\ref{fig:dc_flex_cap_exp}).
At $\pm50\%$ flexibility, installed natural-gas capacity
in 2046 decreases by 10.0, 13.4, and 16.8 GW under
low, medium, and high DC growth, respectively, while
solar capacity increases by 9.5, 13.4, and 18.7 GW.
Under high growth, battery power capacity also declines
by 2.44 GW (31.3\%), suggesting that flexible DC demand
can partially substitute for energy storage.
Despite substantial changes in the generation portfolio, total installed capacity under high growth remains nearly unchanged, increasing by only 0.2 GW relative to the inflexible case. This indicates that the primary impact
of DC flexibility is on the composition of generation
investments instead of the aggregate capacity requirement.
The resulting portfolio accommodates the same electricity
demand with greater renewable capacity and reduced dependence
on dispatchable natural gas, potentially enabling lower
operating costs and fossil-fuel generation.

\begin{figure}[!htbp]
    \centering
    \IfFileExists{Figure_4.pdf}{%
\includegraphics[width=1\linewidth]{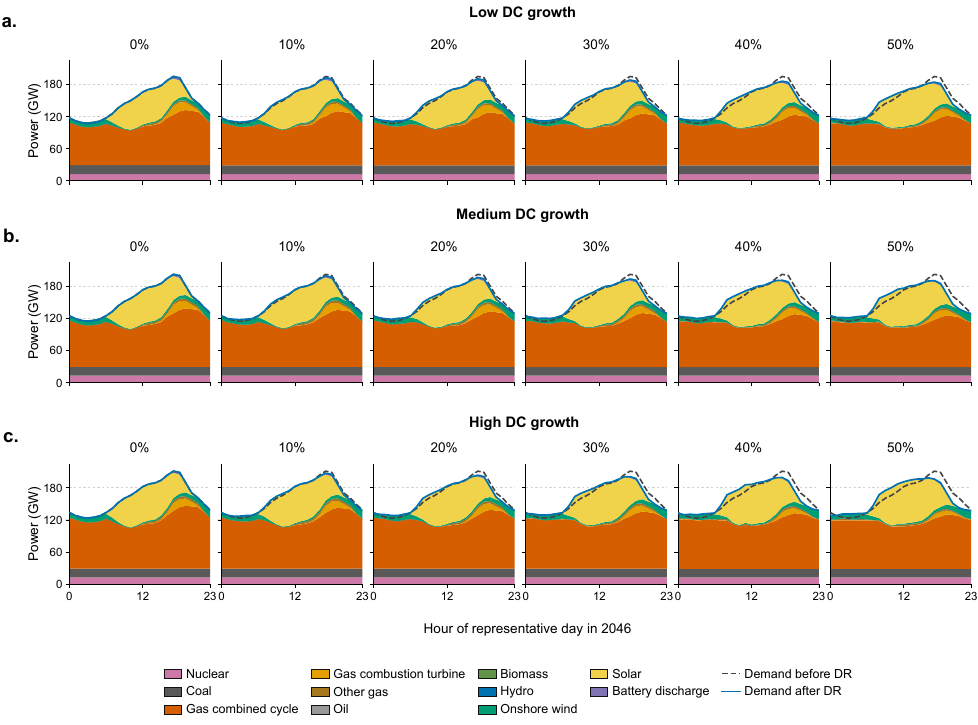}%
}{%
    \PackageWarningNoLine{CLEANZEN}{Missing figure file Figure_4.pdf; showing an explicit placeholder}%
    \fbox{\parbox[c][0.19\textheight][c]{\dimexpr\linewidth-2\fboxsep-2\fboxrule\relax}{%
        \centering\sffamily\small
        \textbf{Original figure PDF not supplied}\\[5pt]
        \texttt{\detokenize{Figure_4.pdf}}\\[5pt]
        Restore this original PDF in the Figures folder.\\
        This frame is not a plot of model results.}}%
}
    \caption{\textbf{Hourly electricity demand and generation dispatch
    under DC flexibility in 2046.}
    \textbf{a,} Representative-day generation dispatch and system
    demand under low DC growth across six flexibility levels
    from 0\% to $\pm50\%$.
    \textbf{b,} Corresponding dispatch and demand profiles under
    medium DC growth.
    \textbf{c,} Corresponding profiles under high DC growth.
    Stacked areas represent electricity generation by technology,
    while dashed lines indicate system demand before DC
    flexibility and solid blue lines show demand after
    optimized shifting. The representative day is selected
    from the 2046 high-growth scenario and held constant
    across all growth and flexibility cases to enable
    direct comparison of hourly demand and dispatch.}
    \label{fig:edc_flex_rep_day}
\end{figure}

The operational response to DC flexibility is illustrated in
Fig.~\ref{fig:edc_flex_rep_day}. At $\pm50\%$ flexibility,
the representative-day system peak in 2046 decreases by
10.6-12.6 GW (5.4-6.0\%) across the three growth
scenarios, while the daily peak-to-trough range narrows
by 18-21\%. The reduction in demand variability is
achieved by shifting consumption from late-afternoon and
evening peaks toward morning and early afternoon hours,
when solar generation is more abundant. Peak reductions
increase with flexibility, although the marginal gains
diminish at higher levels. By aligning electricity
consumption more closely with renewable availability,
DC flexibility reduces the need for dispatchable
generation during peak-demand periods, helping explain
the shift in long-term investment from natural gas
toward solar capacity.

\begin{figure}[!htbp]
    \centering
    \IfFileExists{Figure_5.pdf}{%
\includegraphics[width=1\linewidth]{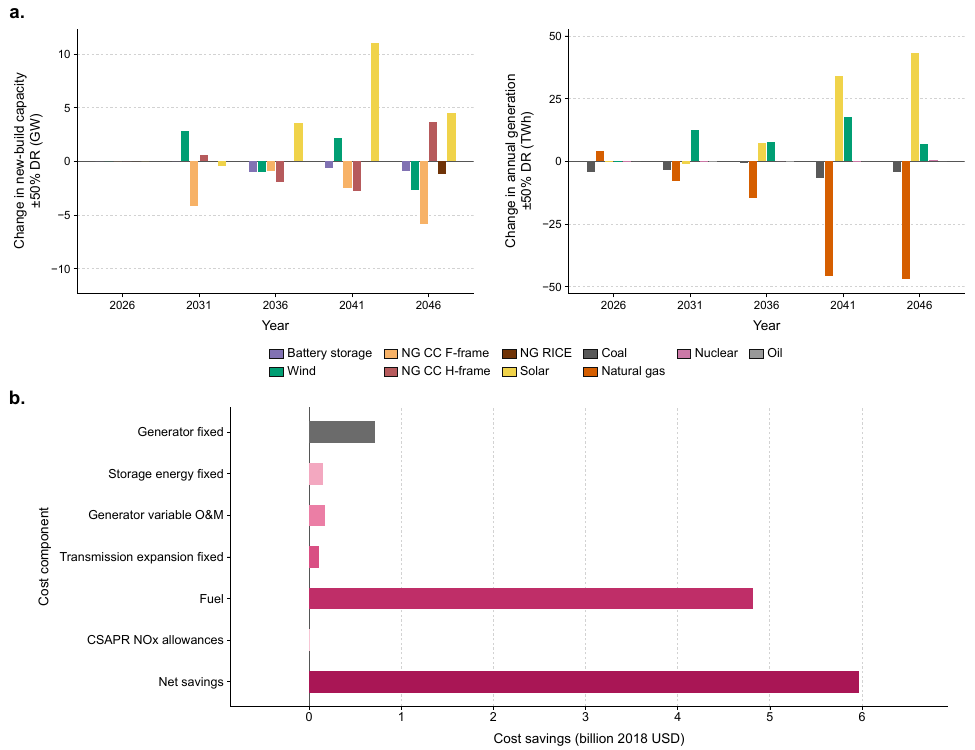}%
}{%
    \PackageWarningNoLine{CLEANZEN}{Missing figure file Figure_5.pdf; showing an explicit placeholder}%
    \fbox{\parbox[c][0.19\textheight][c]{\dimexpr\linewidth-2\fboxsep-2\fboxrule\relax}{%
        \centering\sffamily\small
        \textbf{Original figure PDF not supplied}\\[5pt]
        \texttt{\detokenize{Figure_5.pdf}}\\[5pt]
        Restore this original PDF in the Figures folder.\\
        This frame is not a plot of model results.}}%
}
    \caption{\textbf{Changes in generation investments, electricity
    production, and system costs with DC flexibility.}
    \textbf{a,} Differences in new-build generation capacity
    and annual electricity generation between
    $\pm50\%$ and 0\% DC flexibility under high DC growth,
    shown by technology and investment period. Positive
    values indicate increases with flexibility, while negative
    values indicate reductions. New-build capacity represents
    additions within each investment period rather than
    total installed capacity.
    \textbf{b,} Decomposition of discounted system cost
    savings from $\pm50\%$ DC flexibility relative to
    inflexible demand, including generation investment,
    fixed and variable operating costs, fuel costs, and
    other modeled cost components. Positive values represent
    cost reductions, while negative values indicate
    additional expenditures.}
    \label{fig:dc_flex_changes}
\end{figure}

The resulting changes in annual generation demonstrate how
DC flexibility supports a different long-term generation mix
(Fig.~\ref{fig:dc_flex_changes}a). Under high DC growth,
$\pm50\%$ flexibility reduces natural-gas generation by
47.1 TWh (7.9\%) in 2046, while increasing solar and wind
generation by 43.3 and 7.1 TWh, respectively. The combined
50.3 TWh increase in renewable generation nearly offsets
the reduction in gas generation, while coal generation
declines by another 4.1 TWh. By shifting electricity
consumption toward periods of greater renewable availability,
flexible DC demand provides a form of temporal balancing
that can partially substitute for conventional storage
and dispatchable generation.

These changes also deliver substantial economic benefits
(Fig.~\ref{fig:dc_flex_changes}b). At $\pm50\%$ flexibility,
discounted system costs decrease by USD 3.83, 4.82,
and 5.97 billion under low, medium, and high DC growth,
respectively, corresponding to savings of 1.49-2.16\%
in constant 2018 USD. Fuel-cost reductions account for
approximately 81\% of these savings, while lower generator
fixed costs contribute another 12\%. The dominance of fuel savings indicates that the economic value of flexibility arises primarily from changes in the optimal generation portfolio and its associated dispatch, and not just from avoided capacity investment. Together, our findings suggest that DC flexibility can serve as a demand-side
resource in capacity-expansion planning, reducing the
cost of meeting future electricity requirements while
supporting greater renewable integration.

\subsection*{DC flexibility reduces carbon emissions}

\begin{figure}[!htbp]
    \centering
    \IfFileExists{Figure_6.pdf}{%
\includegraphics[width=\linewidth]{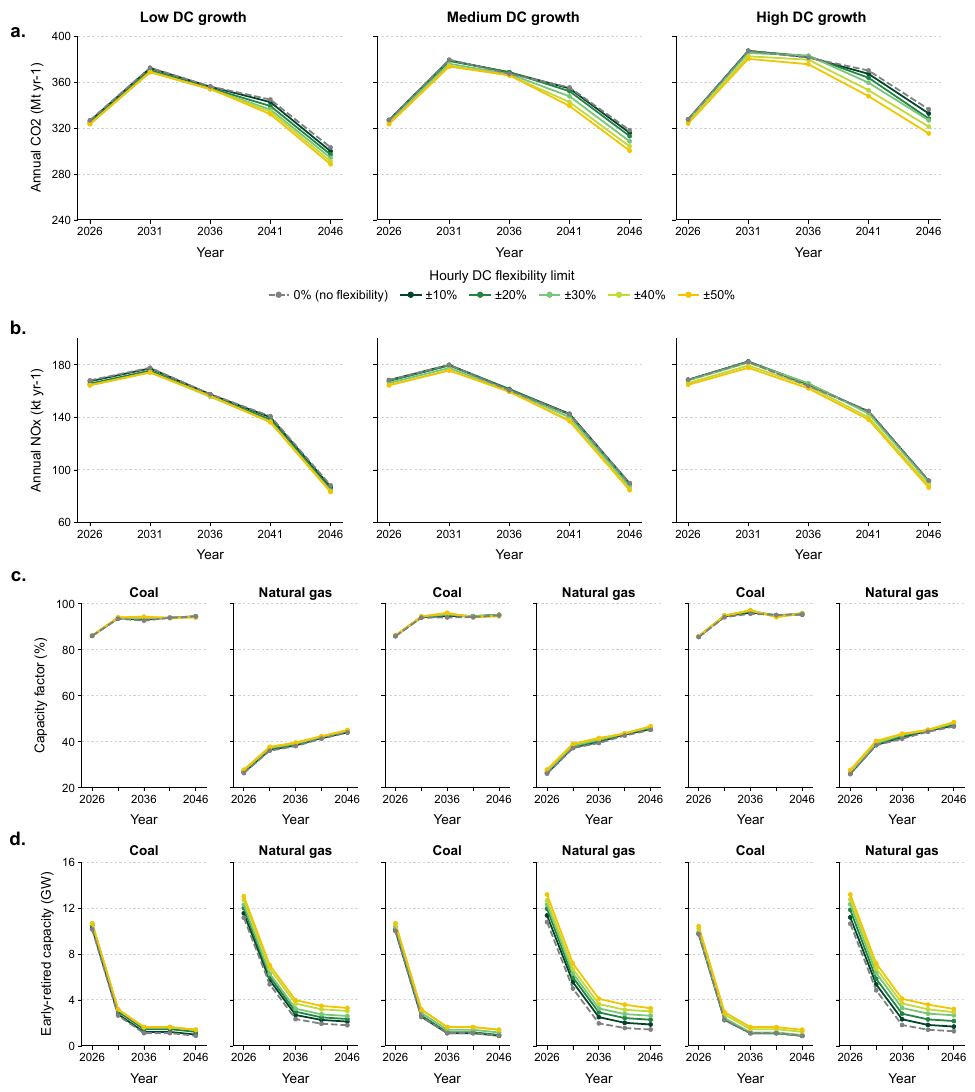}%
}{%
    \PackageWarningNoLine{CLEANZEN}{Missing figure file Figure_6.pdf; showing an explicit placeholder}%
    \fbox{\parbox[c][0.19\textheight][c]{\dimexpr\linewidth-2\fboxsep-2\fboxrule\relax}{%
        \centering\sffamily\small
        \textbf{Original figure PDF not supplied}\\[5pt]
        \texttt{\detokenize{Figure_6.pdf}}\\[5pt]
        Restore this original PDF in the Figures folder.\\
        This frame is not a plot of model results.}}%
}
    \caption{\textbf{Effects of DC flexibility on emissions,
    thermal generation utilization, and early retirements.}
    \textbf{a,} Annual CO$_2$ emissions (Mt) under low,
    medium, and high DC growth across six hourly flexibility
    levels from 0\% to $\pm50\%$.
        \textbf{b,} Estimated annual NO$_x$ emissions (kt),
    calculated using generator-specific annual emission
    rates and fuel consumption. Generators without supplied
NO$_x$ emission factors are excluded.
    \textbf{c,} Fleet-average capacity factors for coal and
    natural-gas generators, calculated as annual electricity
    generation divided by installed power capacity and
    8,760 hours, without adjustment for outages.
    Natural gas includes all modeled gas technologies.
    \textbf{d,} Early-retired coal and natural-gas capacity
    (GW), defined as capacity withdrawn from service
    before reaching its modeled lifetime.}
    \label{fig:dc_flex_emissions}
\end{figure}

We next examine how DC flexibility affects CO$_2$ and
NO$_x$ emissions, thermal-generator utilization, and
early retirements (Fig.~\ref{fig:dc_flex_emissions}).
To account for air-pollution regulations, we extend
SWITCH with a custom representation of CSAPR NO$_x$
allowance costs, incorporating generator-specific
emission rates and annual and ozone-season regulatory
requirements~\citep{EPA_CSAPR}
(see Methods~\href{sec:csapr}{Emissions-allowance costs}, Appendix~\appendixref{app:csapr_classification}-\appendixref{app:csapr_price_calibration}).

Annual CO$_2$ emissions initially increase with
electricity demand before declining as the generation
fleet evolves (Fig.~\ref{fig:dc_flex_emissions}a).
Without flexibility, emissions reach 372.5-387.1 Mt
in 2031 before declining to 303.1-336.3 Mt by 2046
across DC growth scenarios. At $\pm50\%$ flexibility,
2046 emissions decrease by 14.7, 17.8, and 21.0 Mt
(4.8-6.2\%) under low, medium, and high growth,
respectively. Under high growth, reduced natural-gas
generation accounts for approximately 77\% of the
CO$_2$ reduction, with additional contributions from
lower coal generation. The carbon benefits therefore
arise primarily from displacing fossil-fuel generation
through changes in investment and dispatch.

DC flexibility also reduces annual NO$_x$ emissions,
with reductions of 5.13-5.45 kt (5.8-6.0\%) across
DC growth scenarios in 2046, comparable to those in
CO$_2$ (Fig.~\ref{fig:dc_flex_emissions}b).
However, the response is not monotonic.
Under high DC growth in 2036, $\pm30\%$ flexibility
increases NO$_x$ emissions by 1.99 kt (1.2\%), as
dispatch increases coal generation
by 3.30 TWh while reducing natural-gas by 5.26 TWh. At $\pm50\%$, greater renewable deployment
reverses this increase, although plant-level emissions
offsets persist. For instance, reduced generation at
the R S Nelson coal unit avoids 3.79 kt of NO$_x$,
partially offset by a 2.17 kt increase at other coal
units. Thus, NO$_x$ outcomes depend on which generators
respond to demand shifting, with intermediate flexibility
levels potentially increasing emissions despite the
overall benefits at higher flexibility.

Beyond emissions, demand flexibility also alters the
utilization and retirement of thermal generators
(Fig.~\ref{fig:dc_flex_emissions}c-d).
Coal capacity factors remain high, reaching approximately
94-96\% in 2046 across considered scenarios.
Under high DC growth, $\pm50\%$ flexibility increases
the average natural-gas capacity factor from 46.6\%
to 48.5\%, despite reducing annual gas generation by
7.9\%. This occurs because
installed gas capacity decreases by 11.5\%,
proportionally more than its generation. The remaining
gas fleet therefore operates at higher average utilization
even as its overall contribution to electricity supply
declines.

Flexibility also encourages the earlier retirement of thermal
capacity. Under high DC growth in 2046, $\pm50\%$
flexibility increases early-retired natural-gas capacity
from 1.28 to 3.22 GW, while early-retired coal capacity
increases from 0.88 to 1.41 GW. Similar trends emerge
across the other growth scenarios, indicating that
flexible demand reduces the economic need to retain
existing thermal generators. Thus, DC flexibility influences both the
composition and utilization of the thermal fleet,
supporting earlier capacity retirements while concentrating the 
remaining generation within a smaller, more utilized gas fleet.


\subsection*{Coal-plant retention increases emissions despite modest cost savings}

\begin{figure}[!htbp]
    \centering
    \IfFileExists{Figure_7.pdf}{%
\includegraphics[width=1\linewidth]{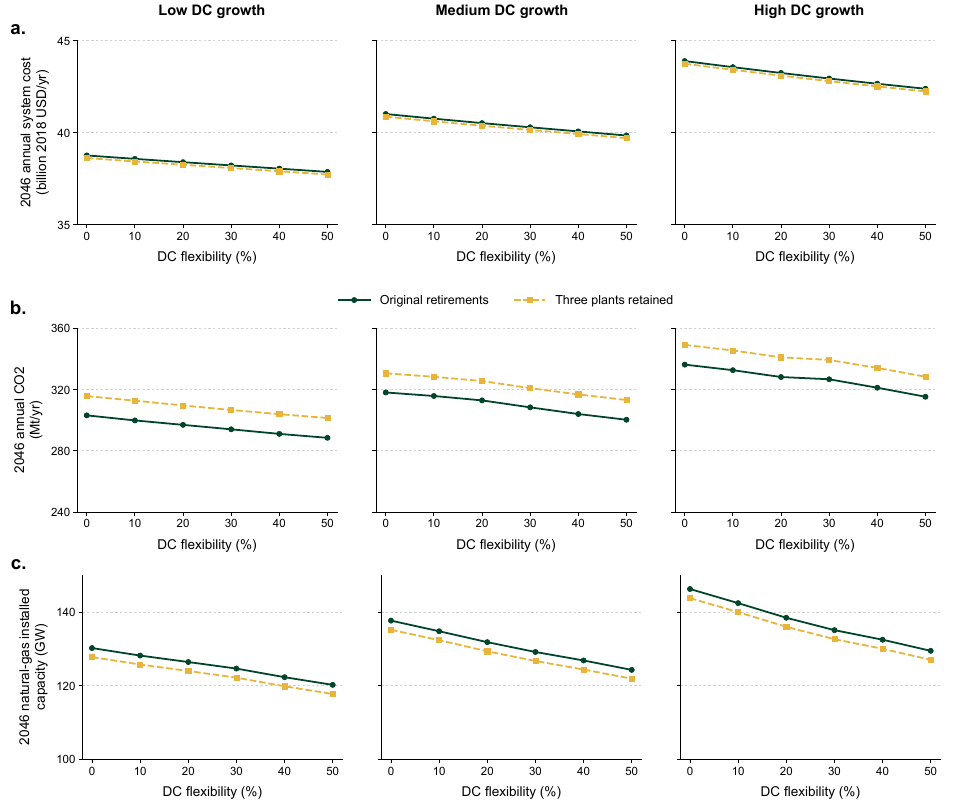}%
}{%
    \PackageWarningNoLine{CLEANZEN}{Missing figure file Figure_7.pdf; showing an explicit placeholder}%
    \fbox{\parbox[c][0.19\textheight][c]{\dimexpr\linewidth-2\fboxsep-2\fboxrule\relax}{%
        \centering\sffamily\small
        \textbf{Original figure PDF not supplied}\\[5pt]
        \texttt{\detokenize{Figure_7.pdf}}\\[5pt]
        Restore this original PDF in the Figures folder.\\
        This frame is not a plot of model results.}}%
}
    \caption{\textbf{Effects of coal-plant retention on system costs,
    carbon emissions, and natural-gas investment in MISO.}
    \textbf{a,} Annual system costs (billion 2018 USD).
    \textbf{b,} Annual CO$_2$ emissions (Mt).
    \textbf{c,} Total installed natural-gas capacity,
    including all modeled gas technologies.
    Columns correspond to low, medium, and high DC growth,
    with hourly DC flexibility ranging from 0\% to
    $\pm50\%$ along the horizontal axis.
    Solid green lines represent the original coal-retirement
    assumptions, while dashed orange lines represent
    compulsory retention of seven generating units at
    F.B. Culley, R.M. Schahfer, and J.H. Campbell,
    totaling 2.485 GW of coal capacity.
    Retention extends the modeled operating lifetimes
    of these units through 2046 and prevents early retirement
    or suspension, without imposing minimum generation
    requirements.}
    \label{fig:coal_retention}
\end{figure}

We conduct a policy-based sensitivity analysis to examine
how compulsory coal-plant retention affects long-term
generation investment, system costs, and emissions.
Recent U.S. Department of Energy emergency orders under
Section~202(c) of the Federal Power Act have directed
the continued availability of generating units at
F.B. Culley and R.M. Schahfer in Indiana and
J.H. Campbell in Michigan
\citep{DOE2026Culley,DOE2026Schahfer,DOE2026Campbell}.
Motivated by these interventions, we consider a
counterfactual scenario in which 2.485 GW of coal
capacity is retained through 2046 by extending the
modeled lifetimes of the affected units and preventing
early retirement. Retention ensures capacity availability,
while generation dispatch remains economically optimized
(see Methods~\hyperref[subsec:generation_modeling]{Retirement and retrofit policies}).

Retaining these coal plants modestly reduces system costs
but substantially increases carbon emissions
(Fig.~\ref{fig:coal_retention}a-b). Across DC growth
and flexibility scenarios, annual system costs in 2046
decrease by USD 141-146 million (0.33-0.37\%),
while CO$_2$ emissions increase by 12.5-13.1 Mt
(3.8-4.5\%). The relative increase in emissions
is therefore more than ten times the percentage
reduction in system costs, revealing a pronounced
environmental trade-off for relatively limited
economic savings. This trade-off persists across all modeled DC growth scenarios and flexibility levels, demonstrating its consistency across the evaluated demand conditions.

Retained coal capacity primarily displaces natural-gas investment (Fig.~\ref{fig:coal_retention}c). Across all scenarios,
installed gas capacity in 2046 decreases by 2.39-2.49 GW,
closely matching the 2.485 GW of retained coal capacity.
Under high DC growth without flexibility, coal generation
increases by 18.7 TWh, while natural-gas generation
declines by 17.7 TWh. The near-equivalent substitution
suggests that allowing these coal plants to retire
primarily induces additional gas investment and generation,
rather than an equivalent expansion of renewables.
Importantly, the benefits of DC flexibility persist under
both retirement assumptions. Under high growth,
$\pm50\%$ flexibility reduces annual system costs by
approximately USD 1.5 billion and CO$_2$ emissions by
21 Mt in 2046, irrespective of whether the coal plants
are retained.

\subsection*{EPA Section 111 accelerates coal retirements at higher system costs}
\phantomsection\label{sec:epa_section111_overview}

We conduct a second policy-based sensitivity analysis to
evaluate how stricter greenhouse-gas regulations affect
long-term generation investment, system costs, and emissions.
The EPA's 2024 Clean Air Act Section~111 standards
established requirements for existing coal-fired generators
based on their planned retirement dates, including
40\% natural-gas co-firing for medium-term units and
90\% carbon capture for long-term units~\citep{EPA_Section111_2024}.
Although these requirements were repealed through a
2026 regulatory action~\citep{EPA2026}, we examine their
potential implications in a counterfactual scenario
that incorporates the original 2024 standards alongside
CSAPR. The regulatory formulation is detailed in
Methods~\hyperref[subsec:generation_modeling]{Retirement and retrofit policies}.

The modeled Section~111 requirements substantially alter
generation investment and emissions
(Appendix Table~\appendixref{tab:section111_comparison}). Under high DC growth without flexibility, original,
unretrofitted coal capacity decreases from 30.7~GW in
the CSAPR baseline to approximately 0.03~GW in the
Section~111 case by 2036. Natural gas provides much of the replacement
generation, with installed capacity increasing by
16.7 GW by 2046 relative to the baseline, alongside
additional wind and solar investment. This shift
reduces annual CO$_2$ emissions from 336.3 to
245.1 Mt in 2046 (27.1\%), but increases full-horizon
discounted system costs by USD 13.49 billion (4.9\%).
The substantial emissions reduction therefore comes
with greater reliance on natural gas and higher
investment and operating costs.

DC flexibility continues to deliver substantial cost and carbon reductions under these additional regulatory constraints.  
With Section~111,
introducing $\pm50\%$ flexibility reduces installed
natural-gas capacity by 17.9 GW and annual CO$_2$
emissions by 16.9 Mt in 2046 relative to the inflexible
policy case, while lowering full-horizon discounted
system costs by USD 6.05 billion. These savings are
comparable to the USD 5.97 billion achieved through
flexibility under the CSAPR baseline, demonstrating
that its economic value persists even when the
generation portfolio is substantially altered by
coal-emission requirements. Flexibility therefore
provides a complementary means of reducing system
costs and emissions without relaxing the modeled
regulatory constraints.
\section*{Discussion}


\textit{DC flexibility changes what gets built, not necessarily how much.}
A central finding of this study is that substantial DC demand
flexibility can reduce system costs and emissions without
necessarily reducing aggregate installed generation capacity.
Under high DC growth, $\pm50\%$ flexibility reduces installed
natural-gas capacity by 16.8 GW and increases solar capacity
by 18.7 GW in 2046, while total installed capacity remains
nearly unchanged. This counterintuitive result offers a different perspective on the conventional interpretation of demand flexibility primarily as a means of avoiding capacity expansion. Instead, by shifting electricity consumption toward periods of greater renewable
availability, flexible demand changes the relative economic
attractiveness of competing generation technologies, enabling
the same electricity requirements to be met through a different
combination of investments and dispatch decisions. The accompanying reduction in battery power capacity by 2.44 GW (31.3\%) further suggests that temporal demand shifting can partially substitute for energy storage. The implications of our results extend beyond DCs: as large flexible loads become increasingly important, evaluating their
contribution solely through avoided capacity investment may
underestimate their broader value in long-term electricity
planning.

\textit{Fuel savings drive the economic value of flexibility.}
Under high DC growth, $\pm50\%$ flexibility reduces
discounted system costs by USD 5.97 billion, with approximately
81\% of the savings attributable to lower fuel expenditures,
compared with only 12\% from reduced fixed generation costs.
This substantial difference highlights that the economic
value of flexible demand is driven predominantly by lower
operating expenditures rather than reductions in generation
capacity costs. By aligning electricity consumption more
closely with renewable availability, flexibility reduces
reliance on fuel-intensive thermal generation, translating
changes in the optimal generation portfolio into sustained
operational savings. Notably, these benefits are achieved without reducing total daily DC electricity consumption, demonstrating
that the timing of electricity consumption can be as
economically consequential as its magnitude. Operational cost savings should, therefore, be an integral component of demand-response valuation for large flexible loads.

\textit{Cleaner emission outcomes depend on which generators respond to flexible demand.}
Beyond reducing system costs, DC flexibility reduces annual CO$_2$  emissions by 4.8--6.2\% in 2046 at $\pm$50\% flexibility across DC growth scenarios. Under high DC growth, natural gas displacement 
accounts for approximately 77\% of the CO$_2$ reduction. 
These reductions emerge from
cost-minimizing investment and dispatch decisions
without an explicit carbon-minimization objective,
indicating that economic and environmental benefits
can align. However, the response is less consistent
for NO$_x$. Although $\pm50\%$ flexibility reduces
annual NO$_x$ emissions by 5.8-6.0\% in 2046,
intermediate flexibility levels can increase emissions
by shifting generation toward more NO$_x$-intensive
coal plants. This non-monotonic response illustrates
that environmental benefits depend on the specific
generators displaced or utilized, not simply on
aggregate fossil-fuel generation.

\textit{Demand flexibility complements, but cannot substitute
for, environmental policy.}
Our policy analyses reveal a trade-off between the
economic value of retaining existing fossil-fuel
infrastructure and its environmental consequences.
Extending the operation of selected coal plants
provides modest system-cost savings but increases
CO$_2$ emissions, primarily by displacing natural-gas
investment and generation. Conversely, imposing the
original 2024 EPA Section~111 requirements reduces
2046 CO$_2$ emissions by 27.1\%, but increases
discounted system costs by 4.9\% relative to the
CSAPR baseline. These contrasting outcomes indicate
that coal-retirement policies can substantially
influence future natural-gas dependence and that
retiring coal capacity does not necessarily lead
to equivalent renewable expansion. Importantly,
DC flexibility continues to provide economic and
carbon-emission benefits under both policy pathways.
Under the modeled Section~111 requirements,
$\pm50\%$ flexibility reduces discounted system
costs by an additional USD 6.05 billion and
2046 CO$_2$ emissions by 6.9\% relative to
inflexible demand under the same policy. Thus, the economic consequences
of environmental regulation are also influenced
by how electricity demand is managed. Flexible
loads can moderate the costs associated
with different generation-policy pathways, although
their benefits do not eliminate the emissions
consequences of retaining coal generation.
Coordinating demand flexibility with generation
retirement and environmental policy is therefore
important for effective capacity planning.

\textit{Coal-retirement policies shape future natural-gas dependence.}
Despite substantial renewable expansion, natural gas
remains an important component of future generation
portfolios, particularly during periods of limited
renewable availability. This trend is consistent with
the EIA Annual Energy Outlook 2026, which anticipates
continued natural-gas and renewable generation growth
\citep{eia2026aeo}. Our policy studies further show
that retaining existing coal capacity primarily displaces
natural-gas investment and generation, whereas stricter
coal-emission requirements increase reliance on natural
gas as replacement capacity. These contrasting outcomes
indicate that coal retirement alone does not guarantee
equivalent renewable expansion. However, DC flexibility
moderates natural-gas dependence across both policy
pathways by reducing the investment and generation
required to accommodate growing electricity demand.

\textit{Rethinking large-load integration in electricity planning.}
The growing electricity requirements of DCs call for
planning approaches that account for both the scale and
operational flexibility of emerging large loads. Our
findings suggest that explicitly representing flexible
demand in capacity-expansion models can inform generation
investment and retirement decisions while accounting for
their economic and environmental consequences.
These results also provide a basis for considering
flexibility commitments in large-load electricity-service
agreements, supported by demand-response programs or
pricing mechanisms that incentivize load shifting.
Such arrangements could allow utilities and DC operators
to coordinate electricity consumption with system
conditions while recognizing the value of flexibility
in long-term planning. Future research should quantify how
these operational and economic considerations affect
the realizable benefits of flexible computing.
Multiscale stochastic capacity-expansion modeling
\citep{huang2022nested} could further extend this analysis
by jointly accounting for uncertainties in long-term DC
demand growth, short-term electricity demand, and renewable
generation.
Ultimately, accommodating rapid DC growth requires
planning not only for the electricity these facilities
consume, but also for how their flexibility influences
the evolution of the electricity supply system.

\section*{Methods}
\phantomsection\label{sec:Methods}

\subsection*{Modeling framework}
\phantomsection\label{subsec:switch_miso}
We use the SWITCH capacity-expansion model \citep{Johnston2019} to study how data-center demand flexibility and emissions policies affect power-system investment and operation. We consider the MISO region and use regional inputs prepared with PowerGenome \citep{schivley2022powergenome}.
 The next subsection introduces the notation and formulates the multiperiod
optimization problem, which jointly determines investments and operating
schedules to minimize total discounted system costs. We then describe the
extensions to SWITCH that allocate DC load growth across zones and allow
each zone to shift DC demand across hours of the same day. The policy
subsections explain how emissions-allowance costs enter the objective and
how the model represents coal-retirement postponement and Section~111
retrofits in separate scenarios.

\subsection*{Notation and optimization problem}
\phantomsection\label{subsec:model_formulation}

Let $\mathcal{Z}$, $\mathcal{G}$, and $\mathcal{P}$ denote the sets of
load zones, generation projects, and investment periods, respectively.
Each investment period $p\in\mathcal{P}$ contains a set of representative
timepoints $\mathcal{T}_p$. Let
$\mathcal{T}=\bigcup_{p\in\mathcal{P}}\mathcal{T}_p$
denote the set of all timepoints, and let $p(t)$ identify the investment
period containing timepoint $t$.

For each generation project $g\in\mathcal{G}$, let $P_t^g$ and $H_t^g$
denote generation dispatch (MW) and fuel heat input (MMBtu/h) at
timepoint $t\in\mathcal{T}$, respectively, with $H_t^g=0$ for
non-fuel-based projects. Let $K_p^g$ and $B_p^g$ denote online capacity
and capacity additions (MW) in investment period $p\in\mathcal{P}$,
respectively.

Each timepoint has a duration $\tau_t$ (h) and an annual representation
weight $w_t$ (h/year). The former is used to enforce energy balance
within representative days, while the latter converts hourly operating
quantities into annual totals. The multiplier $\beta_p$ accounts for
the duration of investment period $p$ and discounting when converting
annual costs to present value.

Let $\boldsymbol{x}$ collect the investment and operating decisions,
including generation dispatch and fuel heat input, and let
$\mathcal{X}$ denote their feasible set. We minimize the present value
of total system costs by solving
\begin{equation}
\begin{aligned}
\min_{\boldsymbol{x}\in\mathcal{X}}\quad
\sum_{p\in\mathcal{P}}\beta_p
\Bigg[
&\underbrace{C_p(\boldsymbol{x})}
_{\text{Annual capital and fixed operating costs}} +\underbrace{
\sum_{t\in\mathcal{T}_p}w_t c_t(\boldsymbol{x})
}_{\text{Annual operating costs excluding allowances}}+\underbrace{
\sum_{t\in\mathcal{T}_p}w_t
\sum_{g\in\mathcal{G}}\kappa_t^g H_t^g
}_{\text{Annual emissions allowance costs}}
\Bigg].
\end{aligned}
\label{eq:planning_objective}
\end{equation}
The annual cost $C_p(\boldsymbol{x})$ includes capital-recovery 
charges and fixed operating costs for generation, storage, and 
transmission. The hourly operating cost $c_t(\boldsymbol{x})$ 
includes fuel expenditures, variable operating costs, and other 
operating costs excluding emissions allowance expenditures.
The coefficient $\kappa_t^g$ denotes the emissions allowance cost 
per unit of fuel heat input (\$/MMBtu) for project $g$ at timepoint 
$t$, as detailed in the subsequent subsection on emissions 
allowance costs.

Retrofit capital-recovery charges and fixed operating costs enter
$C_p$, while variable retrofit operating costs enter $c_t$.
Capital recovery charges continue to accrue for capacity removed 
from service before the end of its financing period, while fixed 
operating costs are incurred only for active capacity.

The feasible set $\mathcal{X}$ incorporates the underlying SWITCH
constraints on technology availability, capacity expansion, generation
dispatch, fuel use, storage operation, transmission, and retirement,
together with the additional demand flexibility and environmental
policy constraints introduced below. A complete notation reference
is provided in Appendix~\appendixref{app:notation}.

\subsection*{Data-center demand construction}
\phantomsection\label{subsec:dc_demand_projection}

We construct DC demand projections in two steps: projecting 
system-wide demand growth and allocating incremental demand across 
load zones using the geographical distribution of announced DC 
projects.

We first assign existing and announced facilities to load zones 
based on their geographical locations. Let $L_0^z$ denote baseline 
average DC demand (MW) in zone $z$, estimated from the reported 
capacity of operating and expanding facilities and an assumed 
utilization rate. Summing across zones gives system-wide baseline 
demand,
\begin{equation}
L_0=\sum_{z\in\mathcal{Z}}L_0^z.
\label{eq:dc_miso_baseline}
\end{equation}

Let $L_p$ denote the projected system-wide average DC demand in 
investment period $p$, obtained from externally specified demand 
growth scenarios. To account for changes in the geographical 
distribution of future DC development, we divide demand growth 
into a set of deployment stages $\mathcal{I}$, each characterized 
by a potentially different spatial distribution of announced 
projects.

Let $W_i^z$ denote the total reported capacity (MW) of announced 
projects used to determine the geographical distribution of new 
DC demand in zone $z$ for deployment stage $i$. For each stage 
with positive total reported capacity, the zonal allocation 
weight is
\begin{equation}
\omega_i^z=
\frac{W_i^z}{\sum_{z'\in\mathcal{Z}}W_i^{z'}},
\qquad
\sum_{z\in\mathcal{Z}}\omega_i^z=1.
\label{eq:dc_allocation_weights}
\end{equation}

Let $\Delta_p^i$ denote the cumulative increase in system-wide 
average DC demand (MW) allocated under deployment stage $i$ 
through investment period $p$, such that
\[
L_p=L_0+\sum_{i\in\mathcal{I}}\Delta_p^i.
\]
Adding each zone's share of these demand increments to its 
baseline gives average DC demand in investment period $p$,
\begin{equation}
L_p^z=L_0^z+
\sum_{i\in\mathcal{I}}\omega_i^z\,\Delta_p^i.
\label{eq:dc_regional_allocation}
\end{equation}
Because the zonal allocation weights sum to one at each stage, 
the allocation preserves the system-wide demand projection,
\[
\sum_{z\in\mathcal{Z}}L_p^z
=L_0+\sum_{i\in\mathcal{I}}\Delta_p^i
=L_p.
\]

For the MISO case study, we consider two deployment stages. 
Demand growth through 2030 is allocated according to the 
geographical distribution of approved, permitted, and 
under-construction projects, whereas subsequent demand growth 
is allocated according to the distribution of all announced 
future projects, including planned and proposed facilities. 
Previously allocated demand remains in its original load zone. 
Baseline average demand is estimated using an assumed utilization 
rate of 85\%.

We assume a constant hourly DC demand profile before shifting 
within each zone and investment period:
\begin{equation}
l_t^z=L_{p(t)}^z.
\label{eq:dc_flat_hourly_load}
\end{equation}
The flexibility model also accommodates time-varying demand 
profiles $l_t^z$, provided that they are consistent with the 
projected electricity consumption. Appendix~\appendixref{app:dc_calibration} documents the MISO facility 
inventory, demand growth assumptions, and spatial allocation 
parameters.

\subsection*{Temporal demand flexibility and power balance}
\phantomsection\label{subsec:dc_flexibility}

At timepoint $t$, total demand in zone $z$ before shifting combines
background electricity demand $b_t^z$ and DC demand $l_t^z$,
\begin{equation}
d_t^z=b_t^z+l_t^z.
\label{eq:dc_total_fixed_load}
\end{equation}
The continuous decision variable $u_t^z$ adjusts DC consumption at $t$.
Positive values increase consumption and negative values reduce it.
The flexibility level $\phi\in[0,1]$ limits the size of the adjustment
to a fraction of DC demand before shifting,
\begin{equation}
-\phi l_t^z\leq u_t^z\leq\phi l_t^z,
\qquad z\in\mathcal{Z},\quad t\in\bigcup_p\mathcal{T}_p.
\label{eq:dc_shift_bounds}
\end{equation}
DC consumption therefore ranges from $(1-\phi)l_t^z$ to $(1+\phi)l_t^z$.
After shifting, the system serves total demand
\begin{equation}
\widetilde d_t^z=d_t^z+u_t^z.
\label{eq:dc_effective_load}
\end{equation}

For each representative day $d\in\mathcal{D}$, let $\mathcal{T}_d$
denote the timepoints in that day. Within each zone, increases and
reductions in DC consumption must balance over the day,
\begin{equation}
\sum_{t\in\mathcal{T}_d}\tau_t u_t^z=0,
\qquad z\in\mathcal{Z},\quad d\in\mathcal{D}.
\label{eq:dc_daily_energy_neutrality}
\end{equation}
For hourly timepoints, $\tau_t=1$ and the hourly adjustments sum to zero.
All timepoints in a representative day share the same occurrence weight,
so the daily balance also preserves annual weighted demand in each zone.

The set $\mathcal{G}^z$ contains the generation projects in zone $z$.
Each project's grid injection $q_t^g$ accounts for any auxiliary power
use for carbon capture and storage (CCS). Net storage injection $S_t^z$ equals discharge minus
charging, and net transmission imports $F_t^z$ account for transfer
losses. The term $V_t^z$ collects the remaining injections and
withdrawals from the selected SWITCH modules, with withdrawals entering
as negative quantities. Together, these quantities must meet zonal demand
at each timepoint,
\begin{equation}
\sum_{g\in\mathcal{G}^z}q_t^g+S_t^z+F_t^z+V_t^z
=\widetilde d_t^z,
\qquad z\in\mathcal{Z},\quad t\in\bigcup_p\mathcal{T}_p.
\label{eq:dc_switch_power_balance}
\end{equation}
Storage projects operate within their energy and power limits, and
interzonal flows respect network transfer limits. We assume lossless
shifting and set its direct and degradation costs to zero. The model
chooses the hourly adjustments $u_t^z$ that minimize system cost subject
to the shift bounds and daily energy balance.

\subsection*{Emissions-allowance costs}
\phantomsection\label{sec:csapr}

We represent the economic effects of CSAPR through exogenously 
specified NO$_x$ allowance prices rather than explicitly modeling 
allowance markets and emission budgets. We consider three modeled 
allowance categories, indexed by 
$\mathcal{A}=\{\mathrm{a},\mathrm{o},\mathrm{e}\}$, denoting the 
annual, original ozone, and expanded ozone categories, 
respectively \citep{EPA_CSAPR}. For each category $k\in\mathcal{A}$, the parameter 
$a_k^g\in[0,1]$ represents the effective fraction of project 
$g$'s emissions subject to allowance requirements, accounting 
for regulatory eligibility, geographical coverage, and generator 
aggregation. Let $r_k^g$ denote the corresponding NO$_x$ 
emission rate (lb/MMBtu), and let $\theta_t^k$ denote the 
fraction of annual hours represented by timepoint $t$ that 
are subject to the temporal requirements of category $k$. 
Given the allowance price $\pi_p^k$ (\$/short ton) in 
investment period $p$, the allowance cost per unit of fuel 
heat input is
\begin{equation}
\kappa_t^g=\frac{1}{2000}
\sum_{k\in\mathcal{A}}
a_k^g\,r_k^g\,\theta_t^k\,\pi_{p(t)}^k.
\label{eq:csapr_marginal_cost}
\end{equation}

The factor $1/2000$ converts pounds to short tons, giving 
$\kappa_t^g$ in \$/MMBtu. In 
Eq.~\eqref{eq:planning_objective}, the term 
$w_t\kappa_t^g H_t^g$ represents the contribution of project 
$g$ at timepoint $t$ to annual allowance costs. For a project 
with constant heat rate $h^g$ (MMBtu/MWh), fuel heat input 
is $H_t^g=h^g P_t^g$. Its allowance cost per MWh of dispatch 
is therefore $h^g\kappa_t^g$ before accounting for any 
incremental CCS auxiliary power consumption.

The annual category covers all hours 
($\theta_t^{\mathrm{a}}=1$), while both ozone categories 
apply during the ozone season and therefore share the same 
temporal coverage fraction 
($\theta_t^{\mathrm{o}}=\theta_t^{\mathrm{e}}$). A project 
can incur both annual and seasonal allowance costs, while 
its two ozone exposure fractions satisfy
$a_{\mathrm{o}}^g+a_{\mathrm{e}}^g\leq 1$.
Projects not subject to any modeled allowance requirements 
have $\kappa_t^g=0$.

Throughout this study, reported NO$_x$ emissions represent estimated
total system emissions, rather than emissions subject to CSAPR
allowance requirements. These emissions are calculated using
generator-specific annual emission rates and fuel consumption,
without weighting by regulatory exposure. Projects for which
emission rates are unavailable are excluded from this calculation.

Appendices~\appendixref{app:csapr_classification}--%
\appendixref{app:csapr_price_calibration}
document project coverage, emission rates, the mapping of 
representative hours to the ozone season, and allowance 
price calibration.

\subsection*{Retirement and retrofit policies}
\phantomsection\label{subsec:generation_modeling}

\paragraph{Retirement postponement.}
In this scenario, selected existing projects stay in service for
$\Delta R$ years beyond their scheduled retirement year $R^g$. The model
determines their dispatch at each timepoint. All other projects follow
their baseline retirement schedules. For the selected projects, we use
baseline cost and performance parameters and set additional refurbishment
expenditure to zero. Appendix~\appendixref{app:coal_retirement_extension}
identifies the MISO units and documents the 30-year extension.

\paragraph{Retrofit eligibility and timing.}
\phantomsection\label{sec:section111}
For each affected parent coal project $g\in\mathcal{C}$, the set
$\mathcal{R}^g$ contains its eligible replacements. The union
$\mathcal{R}$ of these sets comprises co-firing projects $\mathcal{R}_{\mathrm{cf}}$
and CCS projects $\mathcal{R}_{\mathrm{ccs}}$. Each replacement is a
generation project with its own index $j$. Its online capacity, capacity
additions, dispatch, and heat input are $K_p^j$, $B_p^j$, $P_t^j$, and
$H_t^j$, respectively.

Let $p_c$ denote the compliance and retrofit construction period, $p_-$
the preceding period, and $p_e$ the period in which co-firing ends.
From $p_c$ onward, each affected parent coal project has zero online
capacity,
\begin{equation}
K_p^g=0,
\qquad g\in\mathcal{C},\quad p\geq p_c.
\label{eq:s111_base_coal_zero}
\end{equation}
SWITCH's retrofit formulation links replacement construction to suspension
of the parent project. The parent's online capacity in $p_-$ sets an
upper bound on total replacement construction in $p_c$,
\begin{equation}
\sum_{j\in\mathcal{R}^g}B_{p_c}^j\leq K_{p_-}^g,
\qquad g\in\mathcal{C}.
\label{eq:s111_no_resurrection}
\end{equation}
For each eligible replacement, the minimum build and the capacity limit
both equal the full retrofit size $\overline K^g$. The binary variable
$x^j$ records whether the model selects replacement $j$, giving the
capacity addition
\begin{equation}
B_{p_c}^j=\overline K^g x^j,\qquad x^j\in\{0,1\},
\qquad j\in\mathcal{R}^g.
\label{eq:s111_pathway_choice}
\end{equation}
Together with the parent capacity limit and
Eq.~\eqref{eq:s111_no_resurrection}, the full-unit build requirement
allows at most one replacement per unit. The model makes this decision
in $p_c$. If $x^j=0$ for every eligible replacement, the parent unit
retires.

\paragraph{Co-firing.}
For a co-firing project $g\in\mathcal{R}_{\mathrm{cf}}$, $H_t^g(f)$
denotes heat input from fuel $f$. Summing over coal and gas gives total
heat input $H_t^g=\sum_f H_t^g(f)$. In each period $p_c\leq p<p_e$,
gas must supply the prescribed share $\alpha^g$ of annual heat input,
\begin{equation}
\sum_{t\in\mathcal{T}_p}w_t H_t^g(\mathrm{gas})
=\alpha^g\sum_{t\in\mathcal{T}_p}w_t H_t^g.
\label{eq:s111_cofire_share}
\end{equation}
From $p_e$ onward, co-firing capacity satisfies:
\begin{equation}
K_p^g=0,
\qquad g\in\mathcal{R}_{\mathrm{cf}},\quad p\geq p_e.
\label{eq:s111_cofire_end}
\end{equation}

\paragraph{Carbon capture and storage.}
A CCS project $g$ captures a fraction $\eta^g$ of its direct combustion
CO$_2$ emissions. If $\bar e_t^g$ denotes its emission rate before
capture, the residual direct emission rate is
\begin{equation}
e_t^g=(1-\eta^g)\bar e_t^g,
\qquad g\in\mathcal{R}_{\mathrm{ccs}}.
\label{eq:s111_ccs_emissions}
\end{equation}
The model accounts separately for upstream fuel emissions at their full
rate. The incremental auxiliary load consumes a fraction $\ell^g$ of modeled
dispatch $P_t^g$, and the project heat rate $h^g$ determines fuel
use. Net grid injection and heat input are therefore
\begin{equation}
q_t^g=(1-\ell^g)P_t^g,
\qquad H_t^g=h^g P_t^g,
\qquad g\in\mathcal{R}_{\mathrm{ccs}}.
\label{eq:s111_ccs_net_output}
\end{equation}
The resulting heat rate per net MWh is $h^g/(1-\ell^g)$. For projects
with zero incremental auxiliary use, $q_t^g=P_t^g$.
Appendix~\appendixref{app:section111_calibration} documents the retrofit costs,
the capacity basis, and the NO$_x$ assumptions.

\subsection*{MISO case study and data}
\phantomsection\label{subsec:regional_modeling}

The MISO case study groups the IPM regions used in PowerGenome into four
load zones (MISC, MISE, MISS, and MISW) (see Appendix~\appendixref{app:miso_regions}). The 2026--2050 planning horizon spans five
investment periods indexed by their starting years,
\begin{equation}
\mathcal{P}=\{2026,\,2031,\,2036,\,2041,\,2046\}.
\label{eq:s111_model_years}
\end{equation}
Each representative operating period contains 48 hourly timepoints.
For DC shifting, we divide each operating period into two 24-hour days
and impose a separate energy balance for each zone on each day.
All monetary inputs are expressed in constant 2018 USD, 
with 2018 as the financial reference year. Both the interest 
rate and the discount rate are set to 5\%. 

\phantomsection\label{subsec:data_sources}
Generator and operating data come from EIA records processed through PUDL,
including EIA-860M status updates \citep{catalyst_pudl,EIA860M}.
NREL ATB 2023 supplies the technology costs \citep{NREL_ATB_2023}, and
the AEO 2026 Counterfactual Baseline tables supply the updated regional
coal and natural-gas prices \citep{eia2026aeo}. For DC demand, we use
the facility inventory in U.S. DC Map \citep{dcmap2026} and assume an
average electrical load of 85\% of reported capacity \citep{senga2026flexible}.
The low, medium, and high DC growth scenarios draw on published demand
projections \citep{epri2024poweringintelligence,epri2026poweringintelligence}
and span MISO's reported range of near-term DC demand growth
\citep{miso2024ltlf}. Appendix~\appendixref{app:case_study_data} documents data
vintages and preprocessing, and Appendix~\appendixref{app:dc_calibration} gives
the demand and allocation parameters.

Drawing on studies of workload scheduling, power capping, and deferred
execution \citep{acun2026investigating,senga2026flexible,chen2026defer},
we evaluate flexibility levels $\phi\in\{0,0.1,0.2,0.3,0.4,0.5\}$.
Every scenario includes CSAPR allowance costs. At each combination of
demand growth and flexibility, the common CSAPR baseline serves as the
reference for two separate comparisons, one for retirement postponement
and one for Section~111 retrofits.

The retrofit scenario follows the existing-coal provisions of EPA's 2024
Section~111(d) policy design \citep{EPA_Section111_2024}. With $p_c=2031$ and $p_-=2026$,
the coal capacity online in 2026 limits retrofit construction in 2031.
Co-firing requires a 40\% annual gas heat-input share and ends in 2041
($p_e=2041$). CCS projects capture 90\% of direct combustion CO$_2$
emissions. Appendix~\appendixref{app:s111_period_mapping} documents how the regulatory
compliance deadlines are mapped to the model's five-year
investment periods. Appendix~\appendixref{app:section111_calibration} details the
engineering and cost assumptions.

\section*{Acknowledgments}

This work was partially funded by the Abhi Deshmukh
IE Frontiers Program and the CleanZEN initiative at Purdue University's Edwardson School of Industrial Engineering. The authors
thank the developers and contributors of the open-source SWITCH
capacity-expansion model for making it publicly available, and
Melek Ben-Ayed (University of California San Diego) for helpful
discussions on SWITCH and PowerGenome. The authors also thank
Kisal Wijesooriya (Purdue University) and Joseph Michael Johnson
(Purdue University) for their assistance with the early stages
of data collection and analysis.

\section*{Ethics declaration}

Not applicable.

\section*{Data availability}

Existing generator characteristics are derived from EIA data processed through PUDL \citep{catalyst_pudl}, using 2021 annual records and June 2026 EIA-860M updates for generator status and planned retirements \citep{EIA860M}. Existing capacity is based on winter ratings. Technology costs are sourced from NREL ATB 2023, with 2021 as the reference year for existing-unit O\&M costs \citep{NREL_ATB_2023}. PowerGenome provides wind and solar resource profiles, background demand with AEO 2022 Reference growth assumptions, and exogenous distributed-PV adjustments from Cambium 2022 MidCase. For the AEO 2026 experiments, regional coal and natural-gas prices are updated using the Counterfactual Baseline projections, expressed in constant 2018 USD \citep{eia2026aeo}. These updates do not alter other input-data vintages. CSAPR and Section~111 data processing are detailed in Appendices~\appendixref{app:csapr_classification}--\appendixref{app:section111_calibration}.

\section*{Code availability}

This study uses the open-source SWITCH capacity-expansion
model~\citep{Johnston2019}. Details of the simulation
procedures and study-specific code modifications are
available from the corresponding author upon reasonable
request.

\section*{Declaration of interests}

The authors declare no competing interests.

\section*{Author contributions}
DG and WT conceived the study, developed the methodology, data workflow and formulation, performed all analyses, produced the figures, and wrote the manuscript. JH and HS helped with data acquisition and assisted with the formulation and computation. AL, SS, and DJ contributed to the conceptual framing
and refinement of the methodology, conceived the study, supervised the research, acquired funding, provided project administration, and
reviewed and edited the manuscript.

\clearpage

\Urlmuskip=0mu plus 1mu\relax  
\bibliography{ref}

@misc{catalyst_pudl,
  author       = {{Catalyst Cooperative}},
  title        = {Public Utility Data Liberation (PUDL)},
  year         = {2023},
  howpublished = {\url{https://catalyst.coop/pudl/}},
  note         = {Accessed: 2025-11-12}
}

@misc{schivley2022powergenome,
  author       = {Greg Schivley and Ethan Welty and Neha Patankar and Anna Jacobson and Qingyu Xu and Aneesha Manocha and Jesse D. Jenkins},
  title        = {PowerGenome/PowerGenome: v0.5.4},
  version      = {v0.5.4},
  year         = {2022},
  url          = {https://doi.org/10.5281/zenodo.6092712},
  publisher    = {Zenodo},
  note         = {Software}
}

@article{senga2026flexible,
  title   = {Flexible data centers reduce power system costs but can increase emissions},
  author  = {Senga, Juan Ramon L. and Wang, Shen and Knittel, Christopher R.},
  journal = {iScience},
  volume  = {29},
  pages   = {116497},
  year    = {2026},
  doi     = {10.1016/j.isci.2026.116497},
  number = {7}
}

@inproceedings{acun2026investigating,
  title     = {Investigating Power Consumption Flexibility of AI Data Centers for Demand Response Participation},
  author    = {Acun, Fatih and Hankendi, Can and Levine, Ethan and Reynolds, Hudson and Bardwick, Joshua and Coskun, Ayse K.},
  booktitle = {Proceedings of the 17th ACM International Conference on Future and Sustainable Energy Systems},
  series    = {E-Energy '26},
  location  = {Banff, AB, Canada},
  year      = {2026},
  doi       = {10.1145/3744255.3798112},
  pages = {344--348},
  publisher = {Association for Computing Machinery}
}

@inproceedings{chen2026defer,
  title     = {To Defer or To Shift? The Role of AI Data Center Flexibility on Grid Interconnection},
  author    = {Chen, Yize and Zheng, Xiaogui},
  booktitle = {ACM Sustainability Week Companion},
  series    = {ACM Sustainability Week Companion '26},
  location  = {Banff, AB, Canada},
  year      = {2026},
  doi       = {10.1145/3765611.3815593}
}

@misc{dcmap2026,
  title        = {Methodology: How dcmap.us Tracks US Data Centers},
  author       = {{U.S. Data Center Map}},
  year         = {2026},
  howpublished = {\url{https://dcmap.us/methodology/}},
  note         = {Accessed September 2026}
}

@techreport{epri2024poweringintelligence,
  title       = {Powering Intelligence: Analyzing Artificial Intelligence and Data Center Energy Consumption},
  author      = {{Electric Power Research Institute}},
  institution = {Electric Power Research Institute},
  year        = {2024},
  number      = {3002028905},
  url         = {https://www.epri.com/research/products/3002028905}
}

@techreport{epri2026poweringintelligence,
  author      = {Wilson, Thomas F. and Blanford, Geoffrey J. and Bistline, John and Johnson, Nils},
  title       = {Powering Intelligence 2026: Updated Scenarios of U.S. Data Center Electricity Use and Power Strategies},
  institution = {Electric Power Research Institute},
  number      = {3002034697},
  year        = {2026},
  note        = {Accessed September 2026},
  address = {Palo Alto, CA},
  url = {https://esca.epri.com/products/3002034697/}
}

@techreport{miso2024ltlf,
  author      = {{Midcontinent Independent System Operator}},
  title       = {Long-Term Load Forecast Whitepaper},
  institution = {Midcontinent Independent System Operator},
  year        = {2024},
  month       = {December},
  note        = {Accessed October 2026}
}

@techreport{MISO2024,
  author      = {{Midcontinent Independent System Operator}},
  title       = {Long-Term Load Forecast},
  institution = {Midcontinent Independent System Operator},
  year        = {2024},
  month       = dec
}

@misc{EPA_CSAPR_TradingPrograms,
  year = {2026},
  author       = {{U.S. Environmental Protection Agency}},
  title        = {Emissions Trading Programs},
  howpublished = {\url{https://www.epa.gov/emissions-trading/emissions-trading-programs}},
  note         = {Accessed October 2026}
}

@article{Colangelo2026,
  author = {Colangelo, Philip and Coskun, Ayse K.
            and Megrue, Jack and others},
  title = {AI Data Centres as Grid-Interactive Assets},
  journal = {Nature Energy},
  volume = {11},
  pages = {254--261},
  year = {2026},
  doi = {10.1038/s41560-025-01927-1}
}

@article{Johnston2019,
  author = {Johnston, Josiah and Henr{\'i}quez-Auba, Rodrigo
            and Maluenda, Benjam{\'i}n and Fripp, Matthias},
  title = {Switch 2.0: A Modern Platform for Planning
           High-Renewable Power Systems},
  journal = {SoftwareX},
  volume = {10},
  pages = {100251},
  year = {2019},
  doi = {10.1016/j.softx.2019.100251}
}

@misc{EPA_CSAPR,
  year = {2026},
  author = {{U.S. Environmental Protection Agency}},
  title = {Overview of the Cross-State Air Pollution Rule},
  url = {https://www.epa.gov/Cross-State-Air-Pollution/overview-cross-state-air-pollution-rule-csapr},
  note = {Accessed October 2026}
}

@misc{EPA2026,
  author = {{U.S. Environmental Protection Agency}},
  title = {Partial Repeal of the Carbon Pollution Standards
           for Fossil Fuel-Fired Electric Generating Units},
  year = {2026},
  note = {Federal Register, 91 FR 58954--59000},
  url = {https://www.govinfo.gov/content/pkg/FR-2026-09-17/html/2026-19071.htm}
}

@misc{DOE2026,
  author = {{U.S. Department of Energy}},
  title = {2026 DOE Section 202(c) Emergency Orders},
  year = {2026},
  url = {https://www.energy.gov/ceser/2026-doe-202c-orders}
}

@techreport{eia2026aeo,
  author      = {{U.S. Energy Information Administration}},
  title       = {{Annual Energy Outlook 2026}},
  institution = {U.S. Department of Energy},
  year        = {2026},
  month       = {April},
  url         = {https://www.eia.gov/outlooks/aeo/}
}

@misc{pnnl2025im3epri,
  author       = {{Pacific Northwest National Laboratory}},
  title        = {{IM3 + EPRI Data Center Load Projections}},
  year         = {2025},
  publisher    = {U.S. Department of Energy,
                  Office of Scientific and Technical Information},
  url          = {https://www.osti.gov/biblio/3007669},
  note         = {Hourly electricity demand scenarios,
                  2022--2040. OSTI ID: 3007669}
}

@misc{DOE2026Culley,
  author = {{U.S. Department of Energy}},
  title = {Federal Power Act Section 202(c):
           Culley Order No. 202-26-47},
  year = {2026},
  month = sep,
  url = {https://www.energy.gov/ceser/federal-power-act-section-202c-culley-order-no-202-26-47},
  note = {Emergency order issued September 18, 2026}
}

@misc{DOE2026Schahfer,
  author = {{U.S. Department of Energy}},
  title = {Federal Power Act Section 202(c):
           Schahfer Order No. 202-26-46},
  year = {2026},
  month = sep,
  url = {https://www.energy.gov/ceser/federal-power-act-section-202c-schahfer-order-no-202-26-46},
  note = {Emergency order issued September 18, 2026}
}

@misc{DOE2026Campbell,
  author = {{U.S. Department of Energy}},
  title = {Federal Power Act Section 202(c):
           MISO Order No. 202-26-39},
  year = {2026},
  month = aug,
  url = {https://www.energy.gov/ceser/federal-power-act-section-202c-midcontinent-independent-system-operator-miso-order-no-202-1},
  note = {Emergency order concerning the
          J.H. Campbell Generating Plant,
          issued August 14, 2026}
}

@misc{EIA860M,
  author = {{U.S. Energy Information Administration}},
  title = {Preliminary Monthly Electric Generator Inventory (Form {EIA-860M})},
  year = {2026},
  url = {https://www.eia.gov/electricity/data/eia860m/},
  note = {The study configuration selects the June 2026 workbook, june\_generator2026.xlsx}
}

@misc{NREL_ATB_2023,
  author = {{National Renewable Energy Laboratory}},
  title = {2023 Annual Technology Baseline: Electricity},
  year = {2023},
  url = {https://atb.nrel.gov/electricity/2023/technologies},
  note = {Requested ATB edition in the common PowerGenome configuration}
}

@misc{EPA_eGRID2023,
  author = {{U.S. Environmental Protection Agency}},
  title = {Emissions \& Generation Resource Integrated Database ({eGRID2023}), Revision 2},
  year = {2025},
  url = {https://www.epa.gov/egrid/detailed-data},
  note = {2023 operating data; Revision 2 released June 12, 2025; UNIT-level emissions and heat-input fields}
}

@misc{EPA_EIA_Crosswalk,
  year = {n.d.},
  author = {{U.S. Environmental Protection Agency}},
  title = {{EPA--EIA} Power Sector Data Crosswalk},
  url = {https://www.epa.gov/power-sector/power-sector-data-crosswalk},
  note = {Crosswalk between EPA emissions-monitoring unit identifiers and EIA generator identifiers}
}

@misc{EPA_Section111_2024,
  author = {{U.S. Environmental Protection Agency}},
  title = {New Source Performance Standards for Greenhouse Gas Emissions From New, Modified, and Reconstructed Fossil Fuel-Fired Electric Generating Units; Emission Guidelines for Greenhouse Gas Emissions From Existing Fossil Fuel-Fired Electric Generating Units; and Repeal of the Affordable Clean Energy Rule},
  year = {2024},
  howpublished = {Federal Register, 89 FR 39798, May 9, 2024},
  url = {https://www.govinfo.gov/content/pkg/FR-2024-05-09/pdf/2024-09233.pdf},
  note = {The study represents the 2024 existing-coal policy design as a scenario}
}

@misc{EPA_Section111_Factsheet2024,
  author = {{U.S. Environmental Protection Agency}},
  title = {Final Carbon Pollution Standards for Fossil Fuel-Fired Power Plants: Fact Sheet on Standards and Regulatory Impact Analysis},
  year = {2024},
  month = apr,
  url = {https://www.epa.gov/system/files/documents/2024-04/cps-111-fact-sheet-standards-and-ria-2024.pdf}
}

@techreport{EPA_IPM_2023_Ch3,
  author = {{U.S. Environmental Protection Agency}},
  title = {Documentation for the 2023 Reference Case: Chapter 3, Power System Operation Assumptions},
  institution = {U.S. Environmental Protection Agency},
  year = {2024},
  url = {https://www.epa.gov/power-sector-modeling/documentation-2023-reference-case},
  note = {Table 3-24: emission rates for potential new units}
}

@techreport{EPA_IPM_2023_Ch5,
  author = {{U.S. Environmental Protection Agency}},
  title = {Documentation for the 2023 Reference Case: Chapter 5, Emission Control Technologies},
  institution = {U.S. Environmental Protection Agency},
  year = {2024},
  url = {https://www.epa.gov/system/files/documents/2024-04/chapter-5-emission-control-technologies.pdf},
  note = {Tables 5-4 and 5-19: SCR and natural-gas co-firing assumptions}
}

@techreport{EPA_SL_Cofire_2023,
  author = {{Sargent \& Lundy}},
  title = {Natural Gas Co-Firing Memo},
  institution = {Prepared for Eastern Research Group, Inc. and U.S. Environmental Protection Agency},
  year = {2023},
  month = mar,
  url = {https://www.epa.gov/system/files/documents/2024-04/attachment-5-11-natural-gas-co-firing-methodology.pdf},
  note = {Attachment 5-11 to EPA's 2023 Reference Case documentation}
}

@techreport{EPA_IPM_2023_Ch6,
  author = {{U.S. Environmental Protection Agency}},
  title = {Documentation for the 2023 Reference Case: Chapter 6, {CO2} Capture, Storage, and Transport},
  institution = {U.S. Environmental Protection Agency},
  year = {2024},
  url = {https://www.epa.gov/system/files/documents/2024-04/chapter-6-co2-capture-storage-and-transport.pdf},
  note = {Table 6-2: coal retrofit capture-cost and performance assumptions}
}

@techreport{EPA_SL_CCS_2023,
  author = {{Sargent \& Lundy}},
  title = {{IPM} Model Updates to Cost and Performance for {APC} Technologies: {CO2} Reduction Retrofit Cost Development Methodology},
  institution = {Prepared for Eastern Research Group, Inc. and U.S. Environmental Protection Agency},
  year = {2023},
  month = mar,
  number = {Project 13527-002},
  url = {https://www.epa.gov/system/files/documents/2024-04/attachment-6-1-co2-reduction-retrofit-cost-development-methodology.pdf},
  note = {Attachment 6-1 to EPA's 2023 Reference Case documentation}
}

@misc{EPA_NEEDS_2023,
  author = {{U.S. Environmental Protection Agency}},
  title = {National Electric Energy Data System ({NEEDS}), Summer 2023},
  year = {2023},
  url = {https://www.epa.gov/power-sector-modeling/national-electric-energy-data-system-needs},
  note = {Study workbook NEEDS\_rev\_08-07-2023.xlsx, revision August 7, 2023; selected controlled NOx mode used as documented in the appendix}
}

@misc{BLS_CPI_Historical,
  year = {n.d.},
  author = {{U.S. Bureau of Labor Statistics}},
  title = {Consumer Price Index for All Urban Consumers ({CPI-U}): Summary of Annual and Semi-Annual Indexes},
  url = {https://www.bls.gov/regions/mid-atlantic/data/consumerpriceindexannualandsemiannual_table.htm},
  note = {Annual averages used for source-dollar rebasing: 251.107 in 2018 and 292.655 in 2022}
}

@misc{Entergy2024IRPForecast,
  author = {{Entergy Arkansas}},
  title = {2024 Integrated Resource Plan: Stakeholder Updates},
  year = {2024},
  month = apr,
  url = {https://www.entergyarkansas.com/wp-content/uploads/2024/11/IRP-Stakeholder-Kickoff-Meeting1-Slides.pdf},
  note = {April 15, 2024. Allowance-price discussion identifies an EVA Q3 2023 forecast; this presentation does not independently verify the exact numerical anchors retained in this study}
}

@techreport{IEA_Electricity2026,
  author      = {{International Energy Agency}},
  title       = {Electricity 2026},
  institution = {International Energy Agency},
  address     = {Paris, France},
  year        = {2026},
  url         = {https://www.iea.org/reports/electricity-2026}
}

@techreport{HernandezCortes2026,
  author      = {Hernandez-Cortes, Danae and
                 Meng, Kyle C. and
                 Weber, Paige},
  title       = {The Environmental Costs and Geography
                 of U.S. Data Center Expansion},
  institution = {Energy Institute at Haas,
                 University of California, Berkeley},
  type        = {Working Paper},
  number      = {363},
  month       = {May},
  year        = {2026},
  url         = {https://escholarship.org/uc/item/2ts9g6jj}
}

@article{huang2022nested,
  author  = {Huang, Zhouchun and Zheng, Qipeng P. and Liu, Andrew L.},
  title   = {A Nested Cross Decomposition Algorithm for Power System
             Capacity Expansion with Multiscale Uncertainties},
  journal = {INFORMS Journal on Computing},
  year    = {2022},
  volume  = {34},
  number  = {4},
  pages   = {1919--1939},
  doi     = {10.1287/ijoc.2022.1177}
}
\label{PaperLastPage}
\clearpage

\clearpage
\begingroup
\makeatletter
\def\@extra@b@citeb{@App}
\def\@extra@binfo{@App}
\makeatother

\renewcommand{\thepage}{A\arabic{page}}
\setcounter{page}{0}
\thispagestyle{empty}
\vspace*{\fill}
\begin{center}
{\sffamily\fontsize{14}{18}\selectfont Appendix to\par}
\vskip14pt
{\sffamily\bfseries\fontsize{20}{25}\selectfont \PaperTitle\par}
\vskip24pt
{\sffamily\fontsize{12}{16}\selectfont \PaperAuthors\par}
\end{center}
\vspace*{\fill}
\clearpage

\rfoot{\small\sffamily\bfseries\thepage/\pageref{AppendixLastPage}}%
\setcounter{section}{0}
\setcounter{figure}{0}
\setcounter{table}{0}
\setcounter{equation}{0}
\renewcommand{\thesection}{A\arabic{section}}
\renewcommand{\thefigure}{A\arabic{figure}}
\renewcommand{\thetable}{A\arabic{table}}
\renewcommand{\theequation}{A\arabic{equation}}
\renewcommand{\theHsection}{A\arabic{section}}
\renewcommand{\theHsubsection}{A\arabic{section}.\arabic{subsection}}
\renewcommand{\theHsubsubsection}{A\arabic{section}.\arabic{subsection}.\arabic{subsubsection}}
\renewcommand{\theHfigure}{A\arabic{figure}}
\renewcommand{\theHtable}{A\arabic{table}}
\renewcommand{\theHequation}{A\arabic{equation}}

\contentsmargin{3em}
\startcontents[appendix]
\section*{Contents}
{\setlength{\tocsep}{2.5pc}\printcontents[appendix]{}{1}{}}
\listoftables
\clearpage

\section{Section 111 system outcomes}\label{app:section111_outcomes}

\begin{table}[H]
\centering
\caption{MISO system outcomes under high DC growth for the CSAPR baseline
and the scenario that adds Section~111. The two panels report results for
fixed DC demand and for $\pm50\%$ hourly DC flexibility. All costs use
constant 2018 USD. Bold values highlight key outcomes discussed in the
main text.}
\label{tab:section111_comparison}
\footnotesize
\setlength{\tabcolsep}{4pt}
\renewcommand{\arraystretch}{1.00}

\resizebox{\textwidth}{!}{%
\begin{tabular}{lrrrrrr}
\toprule
& \multicolumn{2}{c}{2026}
& \multicolumn{2}{c}{2036}
& \multicolumn{2}{c}{2046} \\
\cmidrule(lr){2-3}
\cmidrule(lr){4-5}
\cmidrule(lr){6-7}
Metric
& Baseline & + Section 111
& Baseline & + Section 111
& Baseline & + Section 111 \\
\midrule

\multicolumn{7}{l}{\textbf{No DC flexibility}} \\
Annual system cost (billion USD/yr)
& 18.4 & 18.2 & 31.6 & 33.9 
& \textbf{43.9} & \textbf{45.5} \\
Annual CO$_2$ emissions (Mt/yr)
& 327.5 & 296.5 & 381.3 & 246.5 
& \textbf{336.3} & \textbf{245.1} \\
Estimated system-wide NO$_x$ emissions (kt/yr)
& 168.68 & 135.29 & 163.98 & 65.89 & \textbf{91.95} & \textbf{27.72} \\
Total installed capacity (GW)
& 182.7 & 176.3 & 264.7 & 274.9 & 355.9 & 361.1 \\
Coal capacity (GW)
& 36.92 & 29.56 & \textbf{30.72} & \textbf{0.03} 
& 16.47 & 0.03 \\
Natural-gas capacity (GW)
& 64.1 & 65.1 & 97.9 & 108.9 
& \textbf{146.3} & \textbf{163.0} \\
Wind capacity (GW)
& 36.7 & 36.7 & 54.5 & 59.6 & 61.2 & 63.9 \\
Solar capacity (GW)
& 29.3 & 29.3 & 65.0 & 71.2 
& \textbf{110.3} & \textbf{113.0} \\
Battery power capacity (GW)
& 0.0 & 0.0 & 1.6 & 1.8 & 7.8 & 7.3 \\
Total generation incl. storage discharge (TWh/yr)
& 680.19 & 680.18 & 1025.67 & 1025.11 & 1318.47 & 1317.77 \\
Coal generation (TWh/yr)
& 276.67 & 232.16 & 257.50 & 104.14 
& \textbf{137.70} & \textbf{0.21} \\
Natural-gas generation (TWh/yr)
& 145.49 & 190.00 & 354.02 & 474.59 & 597.27 & 718.92 \\
Wind generation (TWh/yr)
& 78.09 & 78.04 & 150.37 & 168.23 & 209.91 & 219.72 \\
Solar generation (TWh/yr)
& 63.06 & 63.10 & 148.25 & 162.78 & 257.49 & 264.04 \\
Battery discharge (TWh/yr)
& 0.00 & 0.00 & 0.73 & 0.58 & 2.81 & 2.39 \\
Nuclear generation (TWh/yr)
& 110.74 & 110.74 & 111.28 & 111.28 & 110.49 & 109.70 \\
Other generation (TWh/yr)
& 6.14 & 6.14 & 3.52 & 3.52 & 2.79 & 2.78 \\

\midrule
\multicolumn{7}{l}{\textbf{$\pm50\%$ DC flexibility}} \\
Annual system cost (billion USD/yr)
& 18.3 & 18.1 & 31.0 & 33.2 
& \textbf{42.4} & \textbf{43.9} \\
Annual CO$_2$ emissions (Mt/yr)
& 323.9 & 292.3 & 375.5 & 242.4 
& \textbf{315.3} & \textbf{228.2} \\
Estimated system-wide NO$_x$ emissions (kt/yr)
& 164.82 & 129.65 & 162.10 & 69.61 & \textbf{86.50} & \textbf{26.25} \\
Total installed capacity (GW)
& 179.5 & 174.9 & 259.6 & 274.3 & 356.1 & 360.1 \\
Coal capacity (GW)
& 36.23 & 28.70 & \textbf{30.20} & \textbf{0.03} 
& 15.95 & 0.03 \\
Natural-gas capacity (GW)
& 61.6 & 64.5 & 89.2 & 99.8 
& \textbf{129.5} & \textbf{145.1} \\
Wind capacity (GW)
& 36.7 & 36.7 & 56.4 & 64.0 & 62.6 & 67.3 \\
Solar capacity (GW)
& 29.3 & 29.3 & 68.2 & 76.7 
& \textbf{128.9} & \textbf{128.5} \\
Battery power capacity (GW)
& 0.0 & 0.0 & 0.7 & 0.9 & 5.4 & 5.3 \\
Total generation incl. storage discharge (TWh/yr)
& 680.19 & 680.17 & 1025.05 & 1024.81 & 1316.91 & 1316.63 \\
Coal generation (TWh/yr)
& 272.50 & 226.11 & 256.80 & 114.40 
& \textbf{133.63} & \textbf{0.21} \\
Natural-gas generation (TWh/yr)
& 149.45 & 195.83 & 339.58 & 435.05 & 550.20 & 667.76 \\
Wind generation (TWh/yr)
& 78.16 & 78.16 & 158.11 & 184.89 & 217.00 & 233.84 \\
Solar generation (TWh/yr)
& 63.07 & 63.08 & 155.54 & 175.47 & 300.75 & 299.93 \\
Battery discharge (TWh/yr)
& 0.00 & 0.00 & 0.23 & 0.23 & 1.49 & 1.35 \\
Nuclear generation (TWh/yr)
& 110.87 & 110.87 & 111.28 & 111.27 & 111.05 & 110.73 \\
Other generation (TWh/yr)
& 6.14 & 6.14 & 3.50 & 3.50 & 2.79 & 2.79 \\
\bottomrule
\end{tabular}%
}

\par\smallskip
\begin{minipage}{\textwidth}
\footnotesize
Total installed capacity includes all generation technologies and the
power capacity of storage. The capacity rows report selected technologies.
Coal capacity covers unretrofitted projects only. The reported 0.03~GW
corresponds to 25.9~MW before rounding.

The coal generation row includes output from unretrofitted coal plants,
the full output of coal--gas co-firing plants, and output from coal plants
with carbon capture and storage (CCS). Other generation includes hydro,
biomass, oil, and the remaining technologies. The generation rows sum to
total gross generation before rounding.
Battery discharge contributes to generation, and charging enters as load.
Differences in charging and transmission losses affect the gross
generation needed to serve the same demand.

Bold CO$_2$ and NO$_x$ values compare the 2046 CSAPR baseline with
the Section~111 case at each level of DC flexibility. The NO$_x$ estimates
sum emissions from generators with available annual emission factors across
all MISO zones before CSAPR exposure weighting. Units are thousands of
metric tonnes per typical year.

With fixed DC demand, the present value of system costs over the full
horizon is 276.51~billion USD for the baseline and 290.00~billion USD
with Section~111. With $\pm50\%$ DC flexibility, the corresponding costs
are 270.54 and 283.95~billion USD, yielding discounted system cost
savings of \textbf{5.97~billion USD} and \textbf{6.05~billion USD},
respectively.
\end{minipage}
\end{table}

\clearpage

\section{Spatial representation of MISO}\label{app:miso_regions}

The MISO application groups the IPM regions in PowerGenome into four
SWITCH load zones (MISC, MISE, MISS, and MISW). Table~\ref{tab:miso_regions}
gives the mapping for generator resources, background demand, and DC
facilities. Each operating or announced DC facility enters the zone that
contains its nearest MISO IPM region. These four zones form the set
$\mathcal{Z}$ in the power-balance and demand-flexibility equations.

\begin{table}[htbp]
\centering
\caption{Mapping of MISO IPM regions to SWITCH load zones.}
\label{tab:miso_regions}
\begin{tabular}{lll}
\hline
\textbf{SWITCH zone} &
\textbf{Region} &
\textbf{Constituent IPM regions} \\
\hline
MISC & Central &
MIS\_IL, MIS\_MO, MIS\_INKY \\
MISE & East &
MIS\_LMI \\
MISS & South &
MIS\_AMSO, MIS\_WOTA, MIS\_LA, \\
     &       &
MIS\_AR, MIS\_D\_MS \\
MISW & West &
MIS\_MAPP, MIS\_WUMS, MIS\_MNWI, \\
     &      &
MIS\_IA, MIS\_MIDA \\
\hline
\end{tabular}
\end{table}

\section{Coal-retirement postponement scenario}\label{app:coal_retirement_extension}

The retirement-postponement scenario extends the operating lives of seven
coal units at EIA plants 1012, 6085, and 1710. Together, these units
account for 2,485~MW in the MISC and MISE zones. Raising their maximum
modeled operating age from 65 to 95 years postpones each scheduled
retirement by $\Delta R=30$ years. Six units move from 2026 to 2056 and
one moves from 2038 to 2068 (Table~\ref{tab:coal_retirement_extension}).

The seven units remain available throughout the planning horizon, and
the dispatch model determines their output each hour. All other units
follow their baseline retirement schedules. The postponement scenario uses the common CSAPR baseline at the
specified level of DC flexibility. It
retains baseline cost and performance parameters for the seven units and
sets incremental refurbishment and life-extension expenditure to zero.

\begin{table}[htbp]
\centering
\caption{Coal units and retirement years in the postponement scenario.}
\label{tab:coal_retirement_extension}
\small
\setlength{\tabcolsep}{4pt}
\begin{tabular}{lllrll}
\toprule
EIA plant & MISO & Generator IDs &
Capacity & Original & Extended \\
ID & region & & (MW) &
retirement & retirement \\
\midrule
1012 & MISC &
\texttt{1012\_2}, \texttt{1012\_3}
& 360 & 2026, 2038 & 2056, 2068 \\

6085 & MISC &
\texttt{6085\_17}, \texttt{6085\_18}
& 722 & 2026 & 2056 \\

1710 & MISE &
\texttt{1710\_1}, \texttt{1710\_2},
\texttt{1710\_3}
& 1,403 & 2026 & 2056 \\
\midrule
\multicolumn{3}{r}{Total}
& 2,485 & & \\
\bottomrule
\end{tabular}
\end{table}

\section{Section 111 regulatory timing}\label{app:s111_period_mapping}

Table~\ref{tab:s111_period_mapping} maps dates in the 2024 Section~111
policy design to the model's five-year investment periods
\citepApp{EPA_Section111_2024,EPA_Section111_Factsheet2024}.
The 2031 compliance and retrofit period ($p_c=2031$) represents both
the January~1, 2030 co-firing deadline and the January~1, 2032
retirement/CCS boundary. A parent project's online capacity in the preceding period
($p_-=2026$) sets an upper bound on its replacement capacity.

\begin{table}[htbp]
\centering
\caption{Mapping of Section~111 regulatory dates to SWITCH model years.}
\label{tab:s111_period_mapping}
\begin{tabular}{lll}
\toprule
Policy timing & SWITCH model year & Model treatment \\
\midrule
January 1, 2030 & 2031 & Co-firing compliance begins \\
January 1, 2032 & 2031 & Retirement/CCS compliance boundary \\
January 1, 2039 & 2041 & Co-firing ends \\
\bottomrule
\end{tabular}
\end{table}

The model permits co-firing throughout the 2031--2035 and 2036--2040
periods. Because the latter period spans the January~1, 2039 cessation
date, co-firing ends at the next period boundary ($p_e=2041$). Each parent
project has one retrofit decision in 2031. A CCS replacement can continue
operating in later periods according to its modeled lifetime and
retirement rules. All policy comparisons use this timing.

\section{CSAPR coverage and emission-factor construction}
\label{app:csapr_classification}

\subsection{State and generator classifications}

Table~\ref{tab:csapr_state_classification} groups states by modeled
exposure to three CSAPR NO$_x$ allowance categories. The assignments
draw on EPA's program descriptions
(\citealpApp{EPA_CSAPR}, \citealpApp{EPA_CSAPR_TradingPrograms}).
The set $\mathcal{A}=\{\mathrm{a},\mathrm{o},\mathrm{e}\}$ indexes
the three categories, with
$\mathrm{a}$ for the annual program, $\mathrm{o}$ for the original-ozone
category, and $\mathrm{e}$ for the expanded-ozone category. For project $g$, the effective exposure fraction $a_k^g$
combines state coverage, generator eligibility, and project aggregation.
The two ozone fractions satisfy $a_{\mathrm{o}}^g+a_{\mathrm{e}}^g\leq1$.

\begin{table}[htbp]
\centering
\caption{State assignments for the modeled CSAPR programs. A value of 1
identifies states in the annual NO$_x$ category. Project exposure also
depends on generator eligibility.}
\label{tab:csapr_state_classification}
\small
\begin{tabular}{lcl}
\toprule
State & Annual NO$_x$ & Ozone-season category \\
\midrule
Arkansas (AR) & 0 & Original \\
Iowa (IA) & 1 & Original \\
Illinois (IL) & 1 & Expanded \\
Indiana (IN) & 1 & Expanded \\
Kentucky (KY) & 1 & Expanded \\
Louisiana (LA) & 0 & Expanded \\
Michigan (MI) & 1 & Expanded \\
Minnesota (MN) & 1 & None \\
Missouri (MO) & 1 & Original \\
Mississippi (MS) & 0 & Original \\
Montana (MT) & 0 & None \\
North Dakota (ND) & 0 & None \\
Nebraska (NE) & 1 & None \\
South Dakota (SD) & 0 & None \\
Texas (TX) & 0 & Original \\
Wisconsin (WI) & 1 & Original \\
\bottomrule
\end{tabular}
\end{table}

For existing generators, the eligibility screen uses EIA records to
identify fossil boilers and combustion turbines with nameplate capacity
above 25~MW. For generic new projects, the eligible technologies are
coal, combined-cycle gas, and combustion turbines. Gas reciprocating
internal-combustion engines fall outside both groups. The coal and gas
crosswalks retain the physical EIA generator identifiers. For aggregated
and generic regional resources, the model uses the effective exposure
fractions calculated during input preparation.

\subsection{Annual and ozone-season \texorpdfstring{NO$_x$}{NOx} rates}
\label{app:csapr_emission_rates}

The EPA--EIA Power Sector Data Crosswalk links EIA generator identifiers
to the UNIT records in eGRID2023 Revision~2
\citepApp{EPA_eGRID2023,EPA_EIA_Crosswalk}. Let $\mathcal{U}^g$ denote
the set of distinct EPA/CAMD units matched to project $g$. For measurement
window $k$, unit $u$ reports NO$_x$ mass $M_k^u$ in short tons and heat
input $Q_k^u$ in MMBtu. For a project with positive total heat input in
that window, the annual or ozone-season rate in lb/MMBtu is
\begin{equation}
r_k^g=2000\frac{\sum_{u\in\mathcal{U}^g}M_k^u}
                    {\sum_{u\in\mathcal{U}^g}Q_k^u},
\qquad k\in\{\mathrm{a},\mathrm{o}\},
\label{eq:app_csapr_rate}
\end{equation}
with annual mass and heat input from \texttt{NOXAN} and \texttt{HTIAN},
and ozone-season mass and heat input from \texttt{NOXOZ} and
\texttt{HTIOZ}. Each matched EPA unit contributes once per project,
including when several EIA generator records map to the same unit.
Both ozone categories use the same rate,
$r_{\mathrm{e}}^g=r_{\mathrm{o}}^g$, with category-specific exposure
fractions and allowance prices.

For projects that lack a usable direct rate, the calculation uses
matched resources of the same technology. It first draws on resources
in the same state, then in the same SWITCH region, and finally across
the modeled fleet, taking the first available group. The mapping audit
records the source of each substitute rate. For generic new projects,
EPA's 2023 Reference Case (Table~3-24) supplies rates of
0.011~lb/MMBtu for combined-cycle and combustion-turbine projects and
0.050~lb/MMBtu for coal \citepApp{EPA_IPM_2023_Ch3}. The coal rate also
serves as a proxy for integrated gasification combined-cycle (IGCC)
projects. Appendix~\ref{app:s111_nox_interface} gives the Section~111
replacement-project rates.

The file \texttt{csapr\_generator\_factors.csv} contains each project's
annual and ozone-season rates and three effective exposure fractions.
SWITCH applies the relevant rate to the project's total heat input.
For co-firing projects, this total includes both coal and gas.

For each allowance category, the annual emissions calculation weights
project emissions by exposure and represented hours,
\begin{equation}
E_p^k=\frac{1}{2000}
\sum_{g:\,a_k^g>0}\sum_{t\in\mathcal{T}_p}
 w_t a_k^g\,r_k^g\,\theta_t^k\,H_t^g,
\label{eq:app_csapr_reported_emissions}
\end{equation}
where $E_p^k$ is measured in short tons per typical year. Multiplying
each category's emissions by its allowance price gives the annual
allowance cost in the planning objective,
\begin{equation}
C_p^{\mathrm{NOx}}=\sum_{k\in\mathcal{A}}\pi_p^k E_p^k
=\sum_{t\in\mathcal{T}_p}w_t
  \sum_{g\in\mathcal{G}}\kappa_t^g\,H_t^g.
\label{eq:csapr_total_cost}
\end{equation}
Annual and ozone-season coverage overlap. The quantity $E_p^{\mathrm{a}}$ enters annual-program allowance
accounting. Table~\ref{tab:section111_comparison} reports estimated
system-wide NO$_x$ emissions for generators with available annual
rates, applying each rate to annual fuel heat input before CSAPR
exposure weighting.

\subsection{Ozone-season mapping to representative timepoints}
\label{app:csapr_time_mapping}

Each representative 48-hour cluster $c$ draws its ozone-season
fraction from all original hours assigned to it. Of the $N_c$ hours
in the cluster, $O_c$ fall between May~1 and September~30, giving an
initial fraction of $O_c/N_c$. Clustering uses the first 182 complete two-day blocks of the
non-leap year, covering 8,736 hours. Scaling the cluster
weights to a full year requires the factor
\begin{equation}
\nu=\frac{8760}{8736}.
\label{eq:app_csapr_weight_normalization}
\end{equation}
Dividing each cluster's initial ozone fraction by $\nu$ preserves the
number of represented ozone-season hours. For timepoint $t$ in cluster
$c(t)$, the resulting fraction is
\begin{equation}
\theta_t=\frac{O_{c(t)}}{\nu N_{c(t)}},
\label{eq:app_csapr_ozone_fraction}
\end{equation}
so the two ozone-season programs use
$\theta_t^{\mathrm{o}}=\theta_t^{\mathrm{e}}=\theta_t$. The annual
program covers all hours, with $\theta_t^{\mathrm{a}}=1$. In each
investment period, the weights represent
8,760 hours in a typical year and 3,672 hours in the ozone season,
\begin{equation}
\sum_{t\in\mathcal{T}_p}w_t=8760,
\qquad
\sum_{t\in\mathcal{T}_p}w_t\theta_t=153\times24=3672.
\label{eq:app_csapr_ozone_hours}
\end{equation}
The file \nolinkurl{csapr_timepoint_ozone_fraction.csv} supplies the
ozone-season fractions to SWITCH.

\section{CSAPR allowance-price assumptions and calibration}
\label{app:csapr_price_calibration}

The CSAPR scenarios use exogenous prices for each NO$_x$ allowance
category. Table~\ref{tab:csapr_nominal_anchors} gives the nominal prices
assumed for 2031, 2036, and 2041. The study's preparation records supply
the numerical assumptions for all three categories and associate the
forecast with Entergy/EVA. An Entergy Arkansas 2024 IRP stakeholder
presentation identifies an EVA third-quarter-2023 allowance-price
forecast \citepApp{Entergy2024IRPForecast}.

\begin{table}[htbp]
\centering
\caption{Nominal NO$_x$ allowance-price assumptions from the study's
preparation records (\$/short ton).}
\label{tab:csapr_nominal_anchors}
\small
\begin{tabular}{rrrr}
\toprule
Year & Annual & Original ozone & Expanded ozone \\
\midrule
2031 & 5.18 & 274.69 & 208.56 \\
2036 & 5.65 & 299.87 & 227.88 \\
2041 & 6.23 & 324.14 & 247.10 \\
\bottomrule
\end{tabular}
\end{table}

Let $\widehat\pi_p^k$ denote the nominal price for category
$k\in\mathcal{A}$ in model year $p$. Geometric extrapolation extends
the adjacent five-year price change to the 2026 and 2046 endpoints,
\begin{equation}
\widehat\pi_{2026}^k
 =\frac{(\widehat\pi_{2031}^k)^2}{\widehat\pi_{2036}^k},
\qquad
\widehat\pi_{2046}^k
 =\frac{(\widehat\pi_{2041}^k)^2}{\widehat\pi_{2036}^k}.
\label{eq:app_csapr_price_endpoints}
\end{equation}
A 2\% assumed annual deflator converts nominal allowance prices to
constant 2018 dollars,
\begin{equation}
\pi_p^k=\frac{\widehat\pi_p^k}{(1.02)^{p-2018}}.
\label{eq:app_csapr_price_deflation}
\end{equation}
For AEO fuel-price projections in real dollars, the conversion to
2018 dollars uses historical CPI-U values.

\begin{table}[htbp]
\centering
\caption{Calibrated NO$_x$ allowance prices by model year
(2018 \$/short ton). Values are rounded to six decimal places.}
\label{tab:csapr_calibrated_prices}
\small
\begin{tabular}{rrrr}
\toprule
Model year & Annual & Original ozone & Expanded ozone \\
\midrule
2026 & 4.053309 & 214.758966 & 162.912516 \\
2031 & 4.004308 & 212.344304 & 161.223663 \\
2036 & 3.955900 & 209.956792 & 159.552318 \\
2041 & 3.950791 & 205.555299 & 156.699927 \\
2046 & 3.945689 & 201.246079 & 153.898530 \\
\bottomrule
\end{tabular}
\end{table}

The baseline, Section~111, retirement-postponement, and DC-flexibility
scenarios all use the calibrated prices in
\nolinkurl{csapr\_allowance\_prices.csv}, including the experiments with
updated AEO fuel prices.

\section{Section 111 classification and retrofit calibration}
\label{app:section111_calibration}

\subsection{Eligibility, project construction, and exclusions}
\label{app:s111_eligibility}

The Section~111 scenario uses the operating-horizon categories for existing
coal units in EPA's 2024 guidelines \citepApp{EPA_Section111_2024}.
The classification links EIA generator records and modeled retirement
years to their parent SWITCH projects. Table~\ref{tab:s111_classification}
gives the policy options for each retirement-year category and identifies
the cases that require review.

\begin{table}[htbp]
\centering
\caption{Section~111 classification of parent coal projects by modeled
retirement year $R^g$ and review status.}
\label{tab:s111_classification}
\small
\begin{tabular}{p{0.26\linewidth}p{0.25\linewidth}p{0.39\linewidth}}
\toprule
Input condition & Study classification & Available policy treatment \\
\midrule
$R^g<2032$ & Baseline retirement before 2032
 & Follow the baseline retirement schedule by default. \\
$R^g=2032$ & Boundary case
 & Review the unit before assigning a pathway. \\
$2032<R^g<2039$ & Medium-term candidate
 & Retire or co-fire through the modeled endpoint. \\
$R^g\geq2039$ & Long-term candidate
 & Retire, co-fire through the modeled endpoint, or retrofit with CCS. \\
Missing or mixed retirement information, or another review flag
 & Manual review
 & Apply the policy only to projects explicitly selected for inclusion
   with a consistent parent-project mapping. \\
\bottomrule
\end{tabular}
\end{table}

The project inventory contains 80 candidate co-firing projects and
66 candidate CCS projects. The policy applies to the parent set
$\mathcal{C}$. Five flagged parents fall outside this set following the
manual-review screening. The files \texttt{section\_111\_units.csv}
and \texttt{gen\_retrofits.csv} record unit identifiers, pathway flags,
parent--retrofit links, and review status.

For each parent $g\in\mathcal{C}$, the set $\mathcal{R}^g$ contains its
eligible co-firing and CCS projects. Each replacement $j$ has its own
capacity and dispatch variables. Its minimum build and capacity limit
both equal the full parent retrofit size $\overline K^g$, so the binary
selection variable $x^j$ determines the capacity addition in 2031,
\begin{equation}
B_{2031}^j=\overline K^g x^j,
\qquad x^j\in\{0,1\},\qquad j\in\mathcal{R}^g.
\label{eq:app_s111_full_unit}
\end{equation}
The model offers eligible retrofits in 2031 and omits or fixes at zero
the build variables for ineligible projects. Together, the full-unit
build requirement and the parent capacity limits allow at most one
replacement per parent. A 2031 retrofit requires the full parent unit to have been online
in the preceding period.

\subsection{Co-firing parameters}
\label{app:s111_cofire_calibration}

The co-firing parameters follow Table~5-19 in Chapter~5 of EPA's 2023
Reference Case and the supporting natural-gas co-firing methodology
\citepApp{EPA_IPM_2023_Ch5,EPA_SL_Cofire_2023}. A co-firing replacement
retains its parent's capacity, costs 55.8~\$/kW (55,800~\$/MW) in 2022
dollars, and increases the heat rate by 1\%. For replacement $j$ of
parent $g$, let $c^j$ denote investment cost per MW and let $\Delta f^j$
and $\Delta v^j$ denote the incremental fixed and variable O\&M costs.
The source-year inputs are
\begin{equation}
\begin{aligned}
c^j&=55{,}800\quad(2022\ \$/\mathrm{MW}),\\
h^j&=1.01h^g,\qquad \Delta f^j=\Delta v^j=0,
\qquad j\in\mathcal{R}^g\cap\mathcal{R}_{\mathrm{cf}}.
\end{aligned}
\label{eq:app_s111_cofire_parameters}
\end{equation}
The replacement retains its parent's fixed and variable O\&M costs and
purchases coal and gas. Gas supplies the prescribed share
$\alpha^j=0.40$ of total annual heat input. Table~5-19 applies to
units larger than 25~MW. The input records flag any application of
these parameters to units outside that size range.

\subsection{CCS cost, energy, and capacity basis}
\label{app:s111_ccs_calibration}

Table~6-2 in Chapter~6 of EPA's 2023 Reference Case provides the CCS cost
and capacity-derating inputs, drawing on the Sargent \& Lundy retrofit
methodology \citepApp{EPA_IPM_2023_Ch6,EPA_SL_CCS_2023}. For each parent
unit, the calculation interpolates across the table using the engineering
estimate of unit capacity and the parent's heat rate. The table covers
400--1,000~MW and 9,000--11,000~Btu/kWh. For inputs outside either range,
the calculation uses the nearest boundary value and flags the unit for
review.

Let $\widetilde c^g$, $\widetilde f^g$, and $\widetilde v^g$ denote the
interpolated capital cost (\$/kW), fixed O\&M (\$/kW-year), and variable
O\&M (mills/kWh) for parent $g$. Its CCS replacement $j$ has a fractional
net-power reduction $\ell^j$. The source table expresses capital cost and
fixed O\&M per unit of derated capacity. Multiplying these coefficients
by $1-\ell^j$ converts them to the model's parent-capacity basis,
\begin{equation}
\begin{aligned}
c^j&=1000(0.95)\widetilde c^g(1-\ell^j),\\
\Delta f^j&=1000\widetilde f^g(1-\ell^j),\\
\Delta v^j&=\widetilde v^g,
\qquad j\in\mathcal{R}^g\cap\mathcal{R}_{\mathrm{ccs}}.
\end{aligned}
\label{eq:app_s111_ccs_cost_basis}
\end{equation}
The factor 0.95 applies the 2031 capital-cost learning adjustment. All
source costs use 2022 dollars. One mill/kWh equals one dollar/MWh, and
the variable O\&M coefficient applies per MWh of SWITCH dispatch. The
capture fraction for each CCS project is
\begin{equation}
\eta^j=0.90,\qquad j\in\mathcal{R}_{\mathrm{ccs}}.
\label{eq:s111_ccs_capture}
\end{equation}

Each CCS replacement retains the parent dispatch heat rate, $h^j=h^g$.
The parameter \nolinkurl{gen_ccs_energy_load} sets the fraction of
dispatch consumed by capture equipment in the net-output equation in the
Methods. Across the 66 CCS options, this fraction ranges from approximately
27.77\% to 33.76\%. In 2022 dollars, capital costs range from approximately
1.494 to 1.815 million \$/parent-MW, incremental fixed O\&M from 18,620
to 26,162~\$/parent-MW-year, and incremental variable O\&M from 4.910 to
6.510~\$/MWh of dispatch.

SWITCH uses the parent's winter capacity for both the replacement's
minimum build and its capacity limit. Net deliverable power follows from
that capacity and the auxiliary-load fraction $\ell^j$. The separate
engineering estimate \nolinkurl{net_capacity_after_ccs_mw} uses gross
or nameplate capacity as its starting point. A comparison of the two
net-capacity estimates requires reconciling these capacity bases.

\subsection{Dollar conversion and objective-function integration}
\label{app:s111_cost_accounting}

The historical CPI-U provides the conversion from source-year 2022
retrofit costs to constant 2018 dollars \citepApp{BLS_CPI_Historical}.
For a cost coefficient $\xi(y)$ expressed in year-$y$ dollars, the
conversion is
\begin{equation}
\xi(2018)=\xi(2022)\frac{251.107}{292.655}.
\label{eq:app_s111_dollar_conversion}
\end{equation}
The model adds the converted fixed and variable O\&M increments to the
corresponding parent costs. The project-level retrofit inputs,
\texttt{gen\_build\_costs.csv}, \texttt{gen\_info.csv}, and the applicable
period-specific O\&M inputs record the resulting coefficients.

SWITCH uses 2018 as the financial reference year and 5\% for both the
interest rate and the discount rate. Each replacement inherits its parent's
\texttt{gen\_max\_age}. The retrofit module annualizes the investment cost
and adjusts capital recovery to the parent's remaining lifetime.

Let $A_p^j$ denote the annual capital-recovery charge for replacement
$j$, including the remaining-lifetime adjustment. The coefficients
$f_p^j$ and $v_p^j$ denote total fixed and variable O\&M, and $\Phi_t^j$
denotes hourly fuel expenditure. Together these terms give the following
discounted contribution from all replacement projects,
\begin{equation}
\begin{aligned}
J_{\mathrm{R}}=
\sum_{p\in\mathcal{P}}\beta_p\sum_{j\in\mathcal{R}}
\Bigg[&A_p^j+f_p^j K_p^j\\
&+\sum_{t\in\mathcal{T}_p}w_t
  \left(v_p^j P_t^j+\Phi_t^j\right)\Bigg].
\end{aligned}
\label{eq:s111_cost}
\end{equation}
Capital recovery and fixed O\&M enter $C_p$ in the Methods objective.
The financing schedule governs capital recovery, including during a later
capacity suspension. Variable O\&M and fuel expenditure enter $c_t$.
The allowance term $\kappa_t^j\,H_t^j$ accounts for CSAPR charges on
replacement heat input. The time weights $w_t$ aggregate operating costs
over a typical year, and $\beta_p$ converts each period's annual costs
to present value over its duration.

\subsection{Retrofit \texorpdfstring{NO$_x$}{NOx} rates and interaction with CSAPR}
\label{app:s111_nox_interface}

In the combined scenario, the NO$_x$ emission rate depends on the
retrofit technology. For co-firing projects, the EPA assumption caps the
parent's annual and ozone-season rates at 0.15~lb/MMBtu
\citepApp{EPA_IPM_2023_Ch5},
\begin{equation}
r_k^j=\min\{r_k^g,0.15\},
\qquad k\in\{\mathrm{a},\mathrm{o}\},\quad
j\in\mathcal{R}^g\cap\mathcal{R}_{\mathrm{cf}}.
\label{eq:app_s111_cf_nox}
\end{equation}
The expanded-ozone category uses $r_{\mathrm{e}}^j=r_{\mathrm{o}}^j$.
Each rate applies to the project's combined coal and gas heat input.

For 23 listed CCS options with existing selective catalytic reduction
(SCR), the model assumes year-round control and uses the Mode~2 controlled
NO$_x$ rate from the August~7, 2023 revision of NEEDS for both the annual
and ozone-season rates \citepApp{EPA_NEEDS_2023}. For 25 listed options
requiring new SCR, the \texttt{IPM\_005} scenario sets both rates to
0.05~lb/MMBtu, following the SCR performance entry in EPA Table~5-4
\citepApp{EPA_IPM_2023_Ch5}. Eleven listed fluidized-bed CCS options
inherit their parents' annual and ozone-season rates. The 90\% capture
fraction applies to direct CO$_2$ emissions.

Each listed replacement inherits its parent's CSAPR exposure fractions.
Seven parents and their 14 paired replacement definitions fall outside
the modeled allowance coverage. The factor table contains 594 pre-existing
entries and 132 retrofit entries, for a total of 726 projects. Its
coverage determines which projects contribute to the modeled allowance
costs and program emissions.

\subsection{Scope and limitations of the current-cost scenario}
\label{app:s111_cost_limitations}

The NO$_x$ update changes emission factors only. The scenario carries
forward the existing capital-cost, operating-cost, and auxiliary-load
inputs for SCR and flue-gas desulfurization (FGD).
Twenty-eight CCS cases carry unresolved review flags for the costs of
prerequisite controls. The CCS cost estimates use the capture retrofit
coefficients and proportional auxiliary load described above. Site-specific
CO$_2$ transport and storage costs and potential tax credits remain
unquantified in these estimates.

\section{MISO input data and demand calibration}
\label{app:case_study_data}

\subsection{Power-system data and financial basis}

PowerGenome uses 2021 annual EIA generator and operating data from PUDL
to characterize the existing fleet \citepApp{catalyst_pudl}. The June
2026 EIA-860M inventory supplies updates on generator status and planned
retirements \citepApp{EIA860M}. The model uses winter capacity ratings for
existing generators and NREL ATB 2023 for technology costs, with 2021
as the basis year for existing-unit O\&M \citepApp{NREL_ATB_2023}.
PowerGenome also supplies wind and solar resource groups and their hourly
availability profiles. The Cambium 2022 MidCase distributed-PV profile
enters the model as an exogenous load adjustment.

Background demand follows the AEO 2022 Reference demand-growth assumptions
in PowerGenome. The model adds the zonal DC demand described below.
For the AEO 2026 experiments, we update regional coal and natural-gas
prices after PowerGenome generates the inputs, using the Counterfactual
Baseline electricity-region tables \citepApp{eia2026aeo}. The fuel-price
calibration converts the projections to constant 2018 dollars. The
planning objective discounts system costs to present value.

Five investment periods beginning in 2026, 2031, 2036, 2041, and 2046
cover the 2026--2050 horizon. Each representative operating period
contains 48 one-hour timepoints ($\tau_t=1$ hour). The DC shifting
constraint balances energy separately in each zone on each of the two
24-hour days. Annual operating totals use the representative-hour
weights $w_t$. Appendix~\ref{app:csapr_time_mapping} gives the
normalization checks for annual and ozone-season hours.

\subsection{Data-center inventory and growth assumptions}
\label{app:dc_calibration}
\providecommand{\dclocationref}{\ref{fig:dc_location}}

U.S. DC Map compiles facility and project records from company
announcements, permit and land-use filings, utility and regulatory
records, news reports, and other public industry sources
\citepApp{dcmap2026}. The MISO spatial inventory contains 139 records
(Fig.~\dclocationref{}a). Each facility maps to its nearest MISO
IPM region and then to the corresponding SWITCH load zone in
Table~\ref{tab:miso_regions}. The 68 records with usable power-capacity
estimates supply the data for capacity and load calculations.

Facilities classified as Operating or Expanding account for 5.43~GW of
reported capacity in the 2026 baseline. Depending on the source, reported
capacity can refer to IT power, facility power, interconnection capacity,
or planned buildout. Applying an assumed average utilization of 85\%
gives a baseline DC load of 4.62~GW, or 40.46~TWh/year
\citepApp{senga2026flexible}.

The low, medium, and high growth scenarios use the piecewise annual rates
in Table~\ref{tab:dc_growth_rates}
\citepApp{epri2024poweringintelligence,epri2026poweringintelligence}.
For calendar year $y$, let $L_y$ denote system-wide average DC load
and $\gamma_y$ the growth rate for the selected scenario. Starting
from the 2026 baseline, demand evolves according to
\begin{equation}
L_{2026}=L_0,\qquad L_y=(1+\gamma_y)L_{y-1},\quad y>2026,
\label{eq:app_dc_annual_growth}
\end{equation}
with the first increase in 2027. Across the three scenarios, annual DC
demand increases by 43--82~TWh between 2026 and 2030. MISO reports a
near-term increase of 42--80~TWh \citepApp{miso2024ltlf}.

\begin{table}[htbp]
\centering
\caption{Annual DC demand-growth assumptions. Each rate applies to
growth from the preceding calendar year. The baseline year is 2026.}
\label{tab:dc_growth_rates}
\small
\begin{tabular}{lrrr}
\toprule
Years receiving growth & Low & Medium & High \\
\midrule
2027--2030 & 20\% & 26\% & 32\% \\
2031--2044 & 6\% & 6.5\% & 7\% \\
2045--2050 & 1\% & 2\% & 3\% \\
\bottomrule
\end{tabular}
\end{table}

\subsection{Spatial allocation and flexibility}

Two deployment stages, $\mathcal{I}=\{1,2\}$, determine where new DC
load enters the system. Through 2030, Stage~1 allocates additions in
proportion to capacity in Approved, Permitted, and Under-construction
projects. After 2030, Stage~2 uses the full reported development
pipeline, including Planned and Proposed projects. For investment period
$p$, the cumulative additions are
\begin{equation}
\begin{aligned}
\Delta_p^1&=L_{\min\{p,2030\}}-L_{2026},\\
\Delta_p^2&=L_p-L_{\min\{p,2030\}}.
\end{aligned}
\label{eq:app_dc_stage_increments}
\end{equation}
The annual growth trajectory supplies $L_{2030}$ at the transition between
stages. Earlier additions retain their Stage~1 allocation, and Stage~2
weights apply to subsequent growth.

\begin{table}[htbp]
\centering
\caption{Zonal shares of DC load growth by deployment stage. The allocation
uses the underlying normalized capacity shares. Percentages below are
rounded to one decimal place.}
\label{tab:dc_allocation_parameters}
\small
\begin{tabular}{lrr}
\toprule
Zone & Through 2030 ($\omega_1^z$) & After 2030 ($\omega_2^z$) \\
\midrule
MISC & 28.5\% & 45.3\% \\
MISE & 12.3\% & 9.1\% \\
MISS & 13.4\% & 15.1\% \\
MISW & 45.9\% & 30.5\% \\
\bottomrule
\end{tabular}
\end{table}

Figure~\dclocationref{}b,c shows the spatial inventory and
development pipeline. Before representative-period sampling, the DC
load profile is constant within each zone, year, and scenario.
Flexibility allows hourly consumption to vary while preserving daily
DC energy in each zone. Studies of workload scheduling, power capping,
and delayed execution report flexibility of 18--55\% of average power
consumption and emergency-response reductions of up to 20\%
\citepApp{acun2026investigating,senga2026flexible,chen2026defer}.
These findings motivate the six flexibility levels $\phi=0$, 0.1, 0.2,
0.3, 0.4, and 0.5. Each level bounds the hourly adjustment to aggregate
DC load in a zone.

\section{Notation reference}
\label{app:notation}

Each optimization run corresponds to one combination of demand growth,
flexibility, and policy assumptions. For time-varying quantities, a
superscript identifies the project, zone, program, or deployment stage,
and a subscript identifies the timepoint or investment period. For
example, $P_t^g$ denotes dispatch from project $g$ at timepoint $t$,
and $K_p^g$ denotes its online capacity in period $p$. The function
$p(t)$ gives the period containing $t$. In the demand calibration, $y$
indexes the calendar years in the annual growth trajectory.

For time-independent parameters, a subscript can identify a category or
deployment stage. For example, $a_k^g$ is project $g$'s exposure to
category $k$, and $\omega_i^z$ is the share of stage-$i$ additions in
zone $z$. The subscript $0$ in $L_0^z$ identifies baseline load.
Project-specific constants such as the heat rate $h^g$ carry the project
index alone. In $H_t^g(f)$, the argument $f$ identifies the fuel.
The rates $\bar e_t^g$ and $e_t^g$ denote direct combustion emissions
before and after capture, respectively.

A retrofit replacement uses the same notation as any generation project.
When a parent $g$ and a replacement appear together, $j$ indexes the
replacement, as in $K_p^j$ and $P_t^j$. Membership in
$\mathcal{R}_{\mathrm{cf}}$ or $\mathcal{R}_{\mathrm{ccs}}$ identifies
its technology.

\begin{table}[htbp]
\centering
\caption{Core notation for the planning and demand formulation.}
\label{tab:notation_core}
\footnotesize
\renewcommand{\arraystretch}{1.10}
\begin{tabular}{p{0.26\textwidth}p{0.67\textwidth}}
\toprule
Symbol & Definition \\
\midrule
$\mathcal{Z},z$ & Load zones and zone index. \\
$\mathcal{G},g$ & Generation projects and project index. Storage enters the balance through net storage injection. \\
$\mathcal{G}^z$ & Generation projects in zone $z$. \\
$\mathcal{P},p$ & Investment periods and period index. \\
$\mathcal{T}_p,t,p(t)$ & Representative timepoints in period $p$, timepoint index, and period containing $t$. \\
$\mathcal{D},\mathcal{T}_d$ & Representative days and timepoints in day $d$. \\
$\tau_t,w_t$ & Duration of timepoint $t$ (h) and hours it represents in a typical year (h/year). \\
$\beta_p$ & Present-value multiplier for an annual cost in period $p$. \\
$K_p^g,B_p^g$ & Online capacity and capacity additions (MW). \\
$P_t^g,q_t^g$ & Dispatch before any CCS auxiliary use and resulting grid injection (MW). \\
$H_t^g,h^g$ & Total heat input (MMBtu/h) and dispatch heat rate (MMBtu/MWh). \\
$H_t^g(f)$ & Heat input from fuel $f$ to project $g$ at timepoint $t$ (MMBtu/h). \\
$L_0^z,L_0$ & Baseline average DC loads in zone $z$ and across the system (MW). \\
$\mathcal{I},i$ & DC deployment stages and stage index. \\
$W_i^z,\omega_i^z$ & Reported pipeline capacity in zone $z$ for stage $i$ (MW) and its normalized share. \\
$\Delta_p^i,L_p^z$ & Cumulative system-wide DC load addition from stage $i$ and resulting DC load in zone $z$ (MW). \\
$l_t^z,b_t^z,d_t^z$ & Hourly DC demand, background demand, and their sum before shifting (MW). \\
$u_t^z,\widetilde d_t^z$ & DC demand adjustment and total demand after shifting (MW). \\
$\phi$ & Maximum hourly adjustment as a fraction of baseline DC demand. \\
$S_t^z,F_t^z,V_t^z$ & Net storage injection, net transmission imports, and net contribution from the other balance components (MW). \\
$C_p,c_t$ & Annual fixed and capital-recovery costs (\$/year) and hourly non-allowance operating costs (\$/h). \\
\bottomrule
\end{tabular}
\end{table}

\begin{table}[htbp]
\centering
\caption{Notation for allowance costs and coal-retrofit policies.}
\label{tab:notation_policy}
\footnotesize
\renewcommand{\arraystretch}{1.10}
\begin{tabular}{p{0.26\textwidth}p{0.67\textwidth}}
\toprule
Symbol & Definition \\
\midrule
$\mathcal{A},k$ & Allowance categories and category index. The indices a, o, and e denote annual, original ozone, and expanded ozone. \\
$a_k^g,r_k^g$ & Effective exposure fraction and NO$_x$ emission rate (lb/MMBtu) for project $g$ in category $k$. \\
$\theta_t^k$ & Fraction of represented hours subject to category $k$. Both ozone categories use $\theta_t$. \\
$\pi_p^k,\kappa_t^g$ & Allowance price (\$/short ton) and resulting allowance cost per unit of heat input (\$/MMBtu). \\
$E_p^k$ & Exposure-adjusted annual emissions for allowance category $k$ (short tons/year). \\
$R^g,\Delta R$ & Scheduled retirement year and extension interval (years). \\
$\mathcal{C}$ & Parent coal projects that meet the retrofit policy's eligibility and review criteria. \\
$\mathcal{R}^g,\mathcal{R}$ & Eligible replacements for parent $g$ and the union of all eligible replacements. \\
$\mathcal{R}_{\mathrm{cf}},\mathcal{R}_{\mathrm{ccs}}$ & Co-firing and CCS replacement projects. \\
$j$ & Replacement-project index when parent $g$ appears in the same expression. \\
$p_c,p_-,p_e$ & Compliance and retrofit construction period, preceding period, and period when co-firing ends. \\
$\overline K^g,x^j$ & Full-unit retrofit size (MW) and binary variable for selecting replacement $j$. \\
$\alpha^g$ & Required annual gas heat-input share for a co-firing project. \\
$\eta^g,\ell^g$ & CO$_2$ capture fraction and incremental CCS auxiliary-load fraction. \\
$\bar e_t^g,e_t^g$ & Direct combustion CO$_2$ emission rates before and after capture. \\
\bottomrule
\end{tabular}
\end{table}

\ifdefined\AppHasCites
\clearpage
\bibliographyApp{ref}
\fi

\label{AppendixLastPage}
\clearpage
\endgroup

\end{document}